\documentclass[acmsmall,screen,nonacm]{acmart}

\usepackage{placeins}
\usepackage{flafter}

\usepackage{xurl}
\usepackage{multirow}

\usepackage{subcaption}
\newlength{\datasetPanelHeight}
\usepackage{tcolorbox}
\tcbuselibrary{skins}

\floatstyle{ruled}
\newfloat{algorithm}{tbp}{loa}
\floatname{algorithm}{Algorithm}
\floatstyle{plain}
\newcounter{algline}[algorithm]

\newcommand{\algstep}[2]{%
  \par\noindent\refstepcounter{algline}%
  \hangindent=\dimexpr2.3em+#1em\relax
  \makebox[1.5em][r]{\footnotesize\thealgline}\hspace{.8em}\hspace{#1em}#2\par}
\newcommand{\algfield}[2]{\par\noindent\textbf{#1}\enspace#2\par}

\newtcolorbox{rqanswer}{
  enhanced,colback=black!4,colframe=black!75,
  boxrule=0.2pt,leftrule=1.5pt,rightrule=1.5pt,
  arc=2pt,outer arc=3pt,fontupper=\itshape,
  left=3.5pt,right=3.5pt,top=2pt,bottom=2pt,boxsep=0pt,
  before skip=5pt,after skip=5pt
}

\definecolor{PamInk}{HTML}{202F42}
\definecolor{PamMuted}{HTML}{5D6874}
\definecolor{PamRule}{HTML}{D9DFE6}
\definecolor{PamPaper}{HTML}{F8FAFC}

\RequirePackage{colortbl}
\definecolor{VulBestBG}{HTML}{9EC8AD}
\definecolor{VulSecondBG}{HTML}{D3E7DA}
\definecolor{VulGroupLabel}{HTML}{4D4D4D}
\newcommand{\vcgrouplabel}[1]{{\fontsize{7.2}{9}\selectfont\color{VulGroupLabel}\itshape #1}}
\newcommand{\vcscore}[1]{\makebox[31pt][r]{#1\hspace{4pt}}}
\newcommand{\vcshade}[2]{%
  \leavevmode
  \begingroup
  \rlap{\smash{%
    \color{#1}%
    \rule[-2pt]{31pt}{9pt}%
  }}%
  \vcscore{#2}%
  \endgroup
}

\newcommand{\vcth}[1]{\multicolumn{1}{c}{\textbf{#1}}}
\newcommand{\vcrqtablestyle}{%
  \normalfont\fontsize{9}{10.2}\selectfont
  \setlength{\tabcolsep}{4pt}%
  \renewcommand{\arraystretch}{1.00}%
}
\newcommand{\vcmodeltablestyle}{%
  \vcrqtablestyle
  \fontsize{8.5}{9.4}\selectfont
  \setlength{\tabcolsep}{3.5pt}%
  \renewcommand{\arraystretch}{1.08}%
}

\newcommand{\vccenteredcells}[2][]{%
  \renewcommand{\vcscore}[1]{\makebox[#2][c]{#1##1}}%
  \renewcommand{\vcshade}[2]{%
    \leavevmode\begingroup#1%
    \rlap{\smash{\color{##1}\rule[-0.225em]{#2}{1.025em}}}%
    \makebox[#2][c]{##2}\endgroup
  }%
}
\newcommand{\vcperformancefont}{\fontsize{8.2}{9.5}\selectfont}
\newcommand{\vcscorefont}{\fontsize{8.5}{9.5}\selectfont}
\newcommand{\vcperformancetablestyle}{%
  \vcrqtablestyle
  \fontsize{7.1}{9.5}\selectfont
  \setlength{\tabcolsep}{0.5pt}%
  \renewcommand{\arraystretch}{1.14}%
  \vccenteredcells[\vcscorefont]{21pt}%
}

\newcommand{\vcoriginalcwtablestyle}{%
  \vcmodeltablestyle
  \renewcommand{\arraystretch}{1.00}%
}
\newcommand{\vctablenotestyle}{%
  \par\vspace{4pt}\normalfont\raggedright\fontsize{7.2}{8.7}\selectfont
}

\RequirePackage{tabularx}
\definecolor{DCMuted}{HTML}{515B66}
\definecolor{DCHighlight}{HTML}{EEF3F6}
\definecolor{DCZero}{HTML}{16743A}
\definecolor{DCMissing}{HTML}{B12B38}
\newcommand{\dcstyle}{%
  \normalfont\fontsize{6.6}{7.4}\selectfont
  \setlength{\tabcolsep}{1.2pt}%
  \renewcommand{\arraystretch}{1.00}%
}

\newcommand{\dcMissing}{\textcolor{DCMissing}{\ding{55}}}
\newcommand{\dcZero}{\textcolor{DCZero}{0.00}}
\newcommand{\dcNote}{\par\vspace{4pt}\normalfont\raggedright\fontsize{6.5}{7.7}\selectfont}

\graphicspath{{figures/}}

\setcopyright{none}
\acmDOI{}
\acmISBN{}

\title[What Counts as a Match in Vulnerability Detection?]{What Counts as a Match in Vulnerability Detection? A Dataset with Fine-Grained Annotations Linking Root-Cause Lines to Weakness Types}

\author{Kaixuan Men}
\email{viobert@buaa.edu.cn}
\affiliation{%
  \institution{Beihang University}
  \city{Beijing}
  \country{China}
}

\author{Xiang Gao}
\email{xiang\_gao@buaa.edu.cn}
\affiliation{%
  \institution{Beihang University}
  \city{Beijing}
  \country{China}
}

\author{Tianlin Li}
\email{tianlin001@buaa.edu.cn}
\affiliation{%
  \institution{Beihang University}
  \city{Beijing}
  \country{China}
}

\author{Qingao Dong}
\email{dongqa930@buaa.edu.cn}
\affiliation{%
  \institution{Beihang University}
  \city{Beijing}
  \country{China}
}

\author{Kai Huang}
\email{kaihuang@smu.edu.sg}
\affiliation{%
  \institution{Singapore Management University}
  \city{Singapore}
  \country{Singapore}
}

\author{Xudong Ma}
\email{macaronlin@buaa.edu.cn}
\affiliation{%
  \institution{Beihang University}
  \city{Beijing}
  \country{China}
}

\author{Yongkai Tian}
\email{tianyk@buaa.edu.cn}
\affiliation{%
  \institution{Beihang University}
  \city{Beijing}
  \country{China}
}

\author{Jiahao Fan}
\email{fallqs@buaa.edu.cn}
\affiliation{%
  \institution{Beihang University}
  \city{Beijing}
  \country{China}
}

\author{Yang Liu}
\email{y\_liu@buaa.edu.cn}
\affiliation{%
  \institution{Beihang University}
  \city{Beijing}
  \country{China}
}

\author{Jie Luo}
\authornote{Corresponding author.}
\email{luojie@buaa.edu.cn}
\affiliation{%
  \institution{Beihang University}
  \city{Beijing}
  \country{China}
}

\renewcommand{\shortauthors}{Men et al.}


\makeatletter
\let\metadata@authors\authors
\nxandlist{, }{, }{, }\metadata@authors
\hypersetup{keeppdfinfo,pdftitle={\@title},pdfauthor={\metadata@authors},
  pdfkeywords={\@keywords}}
\let\hyxmp@parse@acmart\relax
\let\hyxmp@prism@schema\relax
\let\hyxmp@prism@extensions\relax
\patchcmd{\hyxmp@construct@packet}
  {xmlns:prism="http://prismstandard.org/namespaces/basic/3.0/"}{}{}
  {\PackageWarning{preprint}{Check the XMP namespace declarations}}
\makeatother
\ifdefined\pdfsuppressptexinfo\pdfsuppressptexinfo=15\relax\fi

\begin{document}

\begin{abstract}
Large language models (LLMs) are widely adopted for automated vulnerability detection, yet classifying a function as vulnerable does not mean diagnosing the underlying flaw.
Under binary supervision or prompting, LLMs often predict correct function labels from surface statistical patterns without identifying \emph{where} a vulnerability originates or \emph{why} it compromises security.
Evaluations based solely on label agreement mask this gap and overestimate diagnostic capability, while existing datasets lack the verified code references needed to evaluate or train root-cause diagnosis.
We therefore introduce \textbf{DiagVul}, a C/C++ dataset of 140,140 functions across 439 Common Weakness Enumeration (CWE) categories.
Each record links a vulnerability's root-cause, sink, and context lines to its specific CWE mechanism and causal explanation, or documents protective safeguards in non-vulnerable code.
To construct these references at scale, our heterogeneous multi-agent framework traces feasible causal paths, verifies line roles through iterative repair review, and validates specific CWE definitions against code evidence via hybrid retrieval.
Manual verification confirms over 90\% accuracy across all annotated fields.
We evaluate ten open-weight and closed-source LLMs using Diagnosis Rate (DR), the percentage of vulnerable functions for which a single response identifies a root-cause line and ranks the corresponding CWE first.
Although seven baselines detect over 60\% of vulnerable functions in binary classification, DR reaches at most 6.36\% for open-weight and 17.97\% for closed-source models, indicating that most positive predictions on vulnerable functions misidentify the underlying flaw.
Re-evaluating models on a widely used external vulnerability benchmark further shows that tightening what counts as a match reverses binary model rankings, dropping the top binary detector from first to fifth.
Across six fine-tuning strategies, binary supervision achieves the highest detection average precision (70.59\%) yet the lowest DR (5.15\%), demonstrating that training on labels alone reinforces surface classification without developing causal understanding.
In contrast, two-stage fine-grained training, which first learns from causal explanations before aligning with concise diagnostic outputs, more than triples DR to 17.45\%, approaching the strongest closed-source model while generalizing across long-tail, unseen, and newly disclosed vulnerabilities.
Overall, these findings show that moving from binary label agreement to verified links between root causes and weakness types is essential for reliable vulnerability evaluation and model training.

\end{abstract}


\maketitle
\hypersetup{pdfcreator={LaTeX with hyperref}}

\section{Introduction}
\label{sec:introduction}
Function-level vulnerability detection is predominantly formulated as a binary classification task~\cite{cheng2025leev,wu2025vulnsc,ullah2026vulnscout,zhao2026dualgraphvuld}, serving as the standard paradigm for both training and evaluating how effectively large language models (LLMs) distinguish vulnerable from benign functions~\cite{ding2025primevul,weissberg2026codemetrics,yang2026procvd}.
In practical security auditing and remediation, however, a positive prediction is actionable only when it identifies \emph{where} a vulnerability originates in the implementation and \emph{why} it compromises security.
Whether prompted directly or fine-tuned on binary labels alone, LLMs often classify a function as vulnerable from surface statistical patterns while attributing the vulnerability to an infeasible execution path or an unrelated benign operation~\cite{risse2025wrongexam}.
Conventional binary metrics such as accuracy, F1, and average precision still award such flawed predictions the same credit as an accurate root-cause analysis.

We define \emph{vulnerability diagnosis} as the joint task of localizing a vulnerability's root-cause statements and identifying its specific Common Weakness Enumeration (CWE) mechanism within a single prediction.
Answering \emph{what counts as a match} in vulnerability evaluation, as well as equipping LLMs via supervised fine-tuning to diagnose root causes rather than rely on surface classification patterns, requires clean code corpora paired with reference annotations that link each confirmed vulnerability's root-cause lines directly to its CWE type.
Existing datasets mined from public advisories and vulnerability-fixing commits~\cite{bigvul,cvefixes}, however, exhibit five structural deficiencies that undermine both reliable evaluation and fine-grained supervised fine-tuning.

\textbf{\MakeLinkTarget*{issue-1}\boldmath\(I_1\)~Code quality.}
Heuristic function extraction misidentifies syntactic boundaries in complex C/C++ files, producing truncated fragments that omit essential guards or control-flow branches, while multi-revision repository mining retains exact and near-duplicate copies~\cite{croft2023dataquality}.
Truncation removes code evidence needed to judge security, whereas duplicates across partitions leak test functions into training.

\textbf{\MakeLinkTarget*{issue-2}\boldmath\(I_2\)~Label reliability.}
Commit-based pipelines routinely label every pre-patch function modified in a fixing commit as vulnerable.
Manual audits of benchmarks such as DiverseVul reveal that fixing commits frequently touch helper routines or caller interfaces solely for refactoring, introducing substantial false-positive labels into functions that harbor no vulnerability themselves~\cite{diversevul,li2025cleanvul}.

\textbf{\MakeLinkTarget*{issue-3}\boldmath\(I_3\)~Localization accuracy.}
Statement- and line-level localization studies and datasets such as ReposVul and SecVulEval commonly derive target lines directly from developer patch diffs~\cite{nguyen2024context,reposvul,secvuleval}.
However, a repair diff records where edits were applied rather than where a flaw originates; for instance, inserting an omitted validation check adds new lines without modifying the downstream operation that lacked protection, conflating root causes with downstream symptoms.
Moreover, a single fixing commit often bundles modifications unrelated to the vulnerability within the same function, such as local refactoring, logging updates, or formatting adjustments, causing diff-based extraction to mislabel benign statements as vulnerable lines.

\textbf{\MakeLinkTarget*{issue-4}\boldmath\(I_4\)~Classification specificity.}
Automated benchmarks such as CVEfixes import CWE tags verbatim from the National Vulnerability Database~\cite{cvefixes,nist_nvd}, propagating coarse advisory abstractions directly into code annotations, including high-level entries that MITRE explicitly discourages (\mbox{CWE-119}~\cite{mitre_cwe119}) or prohibits (\mbox{CWE-264}~\cite{mitre_cwe264}) for root-cause vulnerability mapping.

\textbf{\MakeLinkTarget*{issue-5}\boldmath\(I_5\)~Explanation completeness.}
Corpora such as MegaVul pair extracted functions with raw repository commit messages~\cite{ni2024megavul}.
Because commit logs summarize multi-file changes rather than function-level vulnerability mechanics, they commonly omit triggering conditions and causal paths from root cause to security consequence, limiting their utility for causal fine-tuning.

Recent dataset efforts address subsets of these deficiencies but still face a sharp trade-off between corpus scale and diagnostic granularity (Table~\ref{tab:dataset-comparison}).
PrimeVul deduplicates data from four benchmarks and refines vulnerability labels using security-related commits and CVE descriptions~\cite{ding2025primevul}, while CleanVul uses LLM scores to filter out changes unrelated to vulnerability fixes~\cite{li2025cleanvul}.
Both studies evaluate detectors solely on function-level binary predictions, without assessing whether models can link a vulnerability's root-cause lines to the correct CWE.
Conversely, manually curated benchmarks such as SVEN~\cite{sven} and CASTLE~\cite{castle} attain high annotation fidelity only by restricting sample volume to a few hundred programs and weakness coverage to at most a few dozen CWEs, falling far short of the scale required for supervised fine-tuning across the long tail of software weaknesses.

\begin{table}[!t]
\caption{Comparison of DiagVul with widely used C/C++ vulnerability datasets.}
\label{tab:dataset-comparison}
\centering
\begingroup
\dcstyle
\fontsize{6.6}{8.4}\selectfont
\definecolor{DTBand}{HTML}{E8F4EC}
\renewcommand{\dcMissing}{\textcolor{DCMissing}{\ding{53}}}
\definecolor{DTText}{HTML}{192F2C}
\definecolor{DTDetail}{HTML}{405953}
\setlength{\tabcolsep}{1.25pt}
\renewcommand{\arraystretch}{1.34}
\newcommand{\dtMain}[1]{\textcolor{DTText}{\textbf{#1}}}
\newcommand{\dtBest}[1]{\textcolor{DCZero}{\textbf{#1}}}
\newcommand{\dtBoth}[2]{\raisebox{-3.8pt}[10.8pt][6.2pt]{\vbox{\offinterlineskip\halign{\hfil##\hfil\cr\dtStrut #1\cr\noalign{\kern0.5pt}\dtStrut #2\cr}}}}
\newcommand{\dtStrut}{\rule[-1.25pt]{0pt}{7.1pt}}
\newcommand{\dtHead}[2]{\dtBoth{\textbf{#1}}{\textbf{#2}}}
\newcommand{\dtSub}[1]{{\color{DCMuted}\fontsize{6.2}{7.2}\selectfont #1}}
\newcommand{\dtDetail}[2]{\dtBoth{#1}{\dtSub{#2}}}
\newcommand{\dtOurs}[2]{\dtBoth{\dtMain{#1}}{{\color{DTDetail}\fontsize{6.0}{7.3}\selectfont #2}}}
\newcommand{\dtLab}[1]{\textsuperscript{#1}}
\begin{tabular*}{\linewidth}{@{\extracolsep{\fill}\hspace{3pt}}lrrccc@{\hspace{-2.5pt}}c@{\hspace{4pt}}c@{\hspace{-1.5pt}}cc@{\hspace{3pt}}}
\toprule[0.85pt]
\multirow{2.8}{*}[-0.75pt]{\textbf{Dataset}}
& \multicolumn{3}{c}{\textbf{Coverage}}
& \multicolumn{2}{c}{\textbf{Code quality (\%$\downarrow$)}}
& \multicolumn{4}{c}{\textbf{Annotation sources}} \\
\cmidrule(lr){2-4}\cmidrule(lr){5-6}\cmidrule(lr){7-10}
& \textbf{Vul.} & \textbf{Total} & \textbf{CWEs}
& \dtHead{Lexical}{errors} & \dtHead{Type-1}{duplicates}
& \dtHead{Line}{localization} & \dtHead{CWE}{classification}
& \dtHead{Vulnerable}{code descriptions} & \dtHead{Non-vulnerable}{code descriptions} \\
\midrule
Devign~\cite{devign} & 12,460 & 27,318 & \dcMissing & $<0.01$ & \makebox[16pt][r]{0.34} & \dcMissing & \dcMissing & \dcMissing & \dcMissing \\
BigVul~\cite{bigvul} & 10,900 & 188,636 & 88 & $<0.01$ & \makebox[16pt][r]{1.88} & Diff & \dtDetail{CVE metadata}{CVE Details} & Git commit message & \dcMissing \\
CVEfixes~\cite{cvefixes} & 3,274 & 3,274 & 124 & 1.44 & \makebox[16pt][r]{15.11} & Diff & \dtDetail{CVE metadata}{NVD} & Git commit message & \dcMissing \\
CrossVul~\cite{crossvul} & 4,276 & 8,552 & 104 & \dcZero & \makebox[16pt][r]{9.22} & \dcMissing & \dtDetail{CVE metadata}{NVD} & Git commit message & \dcMissing \\
ReVeal~\cite{reveal} & 2,240 & 22,734 & \dcMissing & 1.80 & \makebox[16pt][r]{1.65} & \dcMissing & \dcMissing & \dtDetail{Issue tracker}{Chromium / Debian} & \dcMissing \\
DiverseVul~\cite{diversevul} & 18,945 & 330,491 & 150 & $<0.01$ & \makebox[16pt][r]{1.45} & \dcMissing & \dtDetail{CVE metadata\dtLab{a}}{NVD} & Git commit message & \dcMissing \\
SVEN~\cite{sven} & 422 & 422 & 8 & \dcZero & \makebox[16pt][r]{0.25} & Diff & Inherited & \dcMissing & \dcMissing \\
ReposVul~\cite{reposvul} & 6,912 & 231,538 & 133 & \dcZero & \makebox[16pt][r]{38.53} & Diff & \dtDetail{CVE metadata}{Mend} & Git commit message & \dcMissing \\
MegaVul~\cite{ni2024megavul} & 17,975 & 353,873 & 175 & \dcZero & \makebox[16pt][r]{4.34} & Diff & \dtDetail{CVE metadata}{NVD} & Git commit message & \dcMissing \\
RealVul~\cite{realvul} & 5,528 & 270,818 & 63 & 0.04 & \makebox[16pt][r]{13.15} & \dtDetail{Diff}{BigVul} & Inherited & \dcMissing & \dcMissing \\
PrimeVul~\cite{ding2025primevul} & 6,968 & 235,768 & 91 & $<0.01$ & \makebox[16pt][r]{4.60} & \dcMissing & Inherited & Git commit message & \dcMissing \\
CleanVul~\cite{li2025cleanvul} & 3,136 & 3,136 & \dcMissing & \dcZero & \makebox[16pt][r]{0.10} & \dcMissing & \dcMissing & Git commit message & \dcMissing \\
CASTLE~\cite{castle} & 150 & 250 & 25 & \dcZero & \makebox[16pt][r]{0.45} & Manual & Manual & Manual & Manual \\
BenchVul~\cite{benchvul}\dtLab{b} & 230 & 230 & 19 & 3.91 & \makebox[16pt][r]{0.96} & \dcMissing & \dtBoth{Source CWE}{Preset CWE} & \dtBoth{Git commit message}{LLM-generated scenario} & \dcMissing \\
SecVulEval~\cite{secvuleval} & 10,998 & 25,440 & 131 & \dcZero & \makebox[16pt][r]{1.00} & Diff & \dtDetail{CVE metadata}{NVD} & Git commit message & \dcMissing \\
\specialrule{0.65pt}{2pt}{0pt}
\rlap{\hspace{-3pt}\smash{\color{DTBand}\rule[-7.8pt]{\linewidth}{20.4pt}}}%
\rule[-7.8pt]{0pt}{20.4pt}\dtMain{DiagVul}
& \dtMain{14,148} & \dtMain{140,140} & \dtBest{439} & \dtBest{0.00} & \makebox[16pt][r]{\dtBest{0.00}}
& \dtOurs{Iterative localization}{Repair review} & \dtOurs{CWE retrieval}{LLM validation}
& \dtOurs{LLM agents}{Causal explanation} & \dtOurs{LLM agents}{Safeguard analysis} \\
\specialrule{0.65pt}{0pt}{0pt}
\end{tabular*}\par
\dcNote
\textbf{Note:} We count distinct numeric CWE IDs in vulnerable samples.
\emph{Inherited} labels come from prior datasets.
RealVul uses BigVul, SVEN uses BigVul and CrossVul, and PrimeVul uses both plus CVEfixes and DiverseVul.
We count CrossVul files, CASTLE programs, and CleanVul function pairs scoring~$\geq 3$.\enspace
\dtLab{a}\,DiverseVul also manually maps developer labels to CWEs.\enspace
\dtLab{b}\,BenchVul has 6 real (top, 4 with messages) and 224 synthetic pairs (bottom).
\par\endgroup
\end{table}

To overcome this trade-off between scale and granularity for both diagnostic evaluation and supervised fine-tuning, we introduce \textbf{DiagVul}, a C/C++ dataset comprising 140,140 functions, including 14,148 vulnerable samples spanning 439 CWE categories.
Unlike datasets that pair locations derived from patches with unverified advisory CWEs~\cite{bigvul,secvuleval}, \textbf{DiagVul} verifies directly against the implementation that each confirmed vulnerability's root-cause, sink, and context lines link to the specific CWE describing its mechanism, while pairing non-vulnerable functions with verified safeguard records to provide balanced positive and negative causal supervision.
Following syntax completeness verification and Type-1, Type-2, and Type-3 clone removal, our heterogeneous multi-agent framework coordinates open-weight coding models with a closed-source reasoning adjudicator to reconcile external claims against reachable execution paths, verify causal line roles through iterative repair review, and retrieve and validate specific CWE definitions against code evidence.
Independent manual auditing confirms over 90\% accuracy across all annotated fields, and controlled ablations verify that heterogeneous agent collaboration, iterative review feedback, and hybrid CWE retrieval each substantially improve annotation reliability and efficiency.

We partition \textbf{DiagVul} via lineage and clone connected components to prevent data leakage, pair it with Test-Fresh, a temporally separated 2026 test set, and evaluate ten open-weight and closed-source LLMs alongside our two-stage fine-tuned models, \textbf{DiagVul-FT}.
Across all unmodified baselines, moving from binary detection to root-cause diagnosis reveals a sharp drop in performance, showing that most positive binary predictions fail to pinpoint the actual root cause and weakness mechanism.
Re-evaluating models on annotated PrimeVul test functions~\cite{ding2025primevul} further demonstrates that tightening \emph{what counts as a match} reverses model rankings, dropping the leading binary detector from first place under label matching to fifth under full diagnosis.
More importantly, comparing six supervised fine-tuning strategies exposes a stark divergence between binary optimization and diagnostic competence.
For instance, fine-tuning Qwen3.5-9B on binary labels alone achieves the highest detection average precision at 70.59\% yet ranks last in Diagnosis Rate at 5.15\%, whereas two-stage fine-grained training, which first learns from causal and safeguard explanations before aligning with concise diagnostic outputs, more than triples Diagnosis Rate to 17.45\%, approaching the strongest closed-source baseline while maintaining strong diagnostic precision under strict false-positive budgets.
Furthermore, these diagnostic gains generalize consistently across prevalent, long-tail, and unseen CWE categories and transfer to newly disclosed 2026 vulnerabilities in Test-Fresh.

Our main contributions are threefold:
\begingroup
\makeatletter
\@beginparpenalty=10000
\makeatother
\setlength{\listisep}{0pt}
\begin{itemize}
  \item \textbf{Large-scale dataset for diagnostic evaluation and supervised fine-tuning.} We construct \textbf{DiagVul}, a C/C++ corpus of 140,140 functions across 439 CWEs partitioned without data leakage to bridge corpus scale and diagnostic granularity. By linking verified root-cause, sink, and context lines to specific CWE mechanisms and causal explanations, alongside safeguard records for non-vulnerable code and temporally separated 2026 test cases, it provides verified supervision for fine-tuning and benchmarking LLMs beyond binary classification.
  \item \textbf{Heterogeneous multi-agent curation framework.} To resolve \hyperlink{issue-1}{\(I_1\)--\(I_5\)} at scale, we design an automated curation pipeline combining syntax completeness and clone filtering across multiple granularities with heterogeneous multi-agent causal verification, localization verified through iterative repair review, and hybrid CWE retrieval and validation against code evidence.
  \item \textbf{Diagnostic evaluation and supervised fine-tuning insights.} Evaluating ten LLMs and six fine-tuning strategies across \textbf{DiagVul} and PrimeVul shows that binary metrics overestimate vulnerability comprehension and reverse model and training rankings, while two-stage supervised fine-tuning enables open-weight models to move beyond surface classification patterns toward transferable root-cause diagnosis under bounded false-positive rates.
\end{itemize}
\endgroup

\section{Motivation}
\label{sec:motivation}
\label{sec:motivating-example}

\begin{figure}[htbp]
\centering
\includegraphics{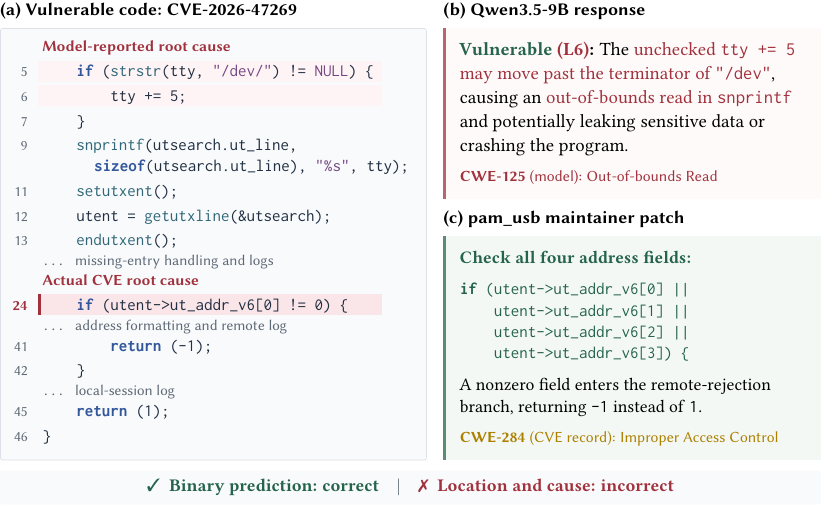}
\caption{\textbf{CVE-2026-47269 in pam\_usb}~\cite{cve202647269}:
a correct vulnerability label with an incorrect cause.
\textbf{(a)} Relevant code; \textbf{(b)} model response;
\textbf{(c)} maintainer's patch~\cite{pamusb2026fix}.
Yellow flags a CWE entry discouraged for vulnerability mapping~\cite{mitre_cwe284}.
Line numbers refer to the complete model input.}
\label{fig:pam-usb-motivation}
\Description{A comparison of a pam_usb function associated with CVE-2026-47269
and the model's exact output. The code includes the snprintf call and utmp lookup;
omission labels describe skipped handling and logging. Keywords, functions, and
strings have distinct syntax colors. The incomplete address check at line 24 is marked with
a red background, a red side rule, a bold line number, and an Actual CVE root cause label.
Lines five and six are highlighted together beneath a Model-reported root cause
heading aligned with the Actual CVE root cause heading above line 24.
The response text preserves the original model quotation, which names line six.
The annotation beneath the quotation shows the model's CWE-125
(Out-of-bounds Read) prediction.
The maintainer-patch panel identifies CWE-284, Improper Access Control, as the
classification assigned in the CVE record. A yellow note flags this high-level
Pillar entry as discouraged for vulnerability mapping.
The response and repair use light tinted backgrounds with thin red and green side rules.
Green marks the correct
vulnerable label and the corrected guard; red marks the incorrect location and causal claims.
The model correctly predicts vulnerable but reports line six. Its proposed
input slash-dev makes the line-five condition false, so line six is not
executed. The maintainer's patch replaces the incomplete first-field check with a
logical OR over all four address fields, routing remote sessions to return minus one.
Binary prediction is correct; the reported location and cause are incorrect.}
\end{figure}

A correct binary vulnerability verdict frequently conceals a flawed diagnosis: an LLM can flag a vulnerable function by fabricating an execution path that is impossible under the function's own control-flow guards, yet any benchmark scoring only the binary label still credits that prediction as a true positive.
Figure~\ref{fig:pam-usb-motivation} illustrates this phenomenon on CVE-2026-47269~\cite{cve202647269}, an authentication bypass in pam\_usb's \texttt{deny\_remote} enforcement~\cite{pamusb2026advisory} within \texttt{pusb\_is\_tty\_local}, which inspects a session's \texttt{utmpx} entry to determine whether a login request originates locally.
Supplying the complete 46-line function to Qwen3.5-9B~\cite{qwen2026qwen35} and comparing its output against both the implementation and the maintainer's fix exposes a complete disconnect between verdict accuracy and vulnerability comprehension.

The actual vulnerability originates from the incomplete IPv6/IPv4-mapped address check at L24.
For a remote session carrying an IPv4-mapped address such as \texttt{::ffff:192.0.2.1}, the four 32-bit words of \texttt{ut\_addr\_v6} take the pattern \texttt{[0, 0, nonzero, nonzero]}; because L24 inspects only \texttt{ut\_addr\_v6[0]}, the guard evaluates to false, skipping the remote-rejection branch and reaching L45 to return \texttt{1} (local), thereby bypassing \texttt{deny\_remote} (fixed by checking all four fields in the maintainer's patch~\cite{pamusb2026fix}).
In Figure~\ref{fig:pam-usb-motivation}(b), however, Qwen3.5-9B completely misses L24 and instead attributes an out-of-bounds read (CWE-125)~\cite{mitre_cwe125} to the pointer advance \texttt{tty += 5} at L6, claiming that input \texttt{"/dev"} drives \texttt{tty} past its null terminator into \texttt{snprintf} at L9.
In reality, L6 executes only when L5 confirms that \texttt{tty} contains the five-character substring \texttt{"/dev/"}—a condition falsified by the model's own proposed input \texttt{"/dev"}—meaning the reported path is infeasible.

Accurately evaluating diagnostic predictions also requires separating causal line roles and enforcing weakness specificity.
Along the true execution path, L24 is the \emph{root cause} where the incomplete check fails, L45 is the \emph{sink} where the remote session is misclassified as local, and surrounding statements serve as \emph{context}.
Equally important, although the upstream CVE record tags this flaw as CWE-284 (Improper Access Control)~\cite{cve202647269} (Figure~\ref{fig:pam-usb-motivation}(c)), MITRE designates CWE-284 as a high-level \emph{Pillar} discouraged for root-cause mapping~\cite{mitre_cwe284}.
Comparing the code mechanism against candidate CWE definitions instead identifies CWE-1023 (Incomplete Comparison with Missing Factors)~\cite{mitre_cwe1023}, which precisely captures the omitted address words at L24; crediting CWE-284 would match coarse advisory metadata while missing the underlying code weakness.

What, then, counts as a match?
We count a diagnosis as correct only when a single prediction flags the function as vulnerable, identifies at least one root-cause line, and ranks the specific CWE governing that same vulnerability first—here binding L24 to CWE-1023.
Constructing such code-verified links across hundreds of weakness types motivates the design of \textbf{DiagVul}, detailed next in Section~\ref{sec:methodology}.

\section{Design and Construction of DiagVul}
\label{sec:methodology}
\begin{figure}[tbp]
  \centering
  \includegraphics[width=\linewidth]{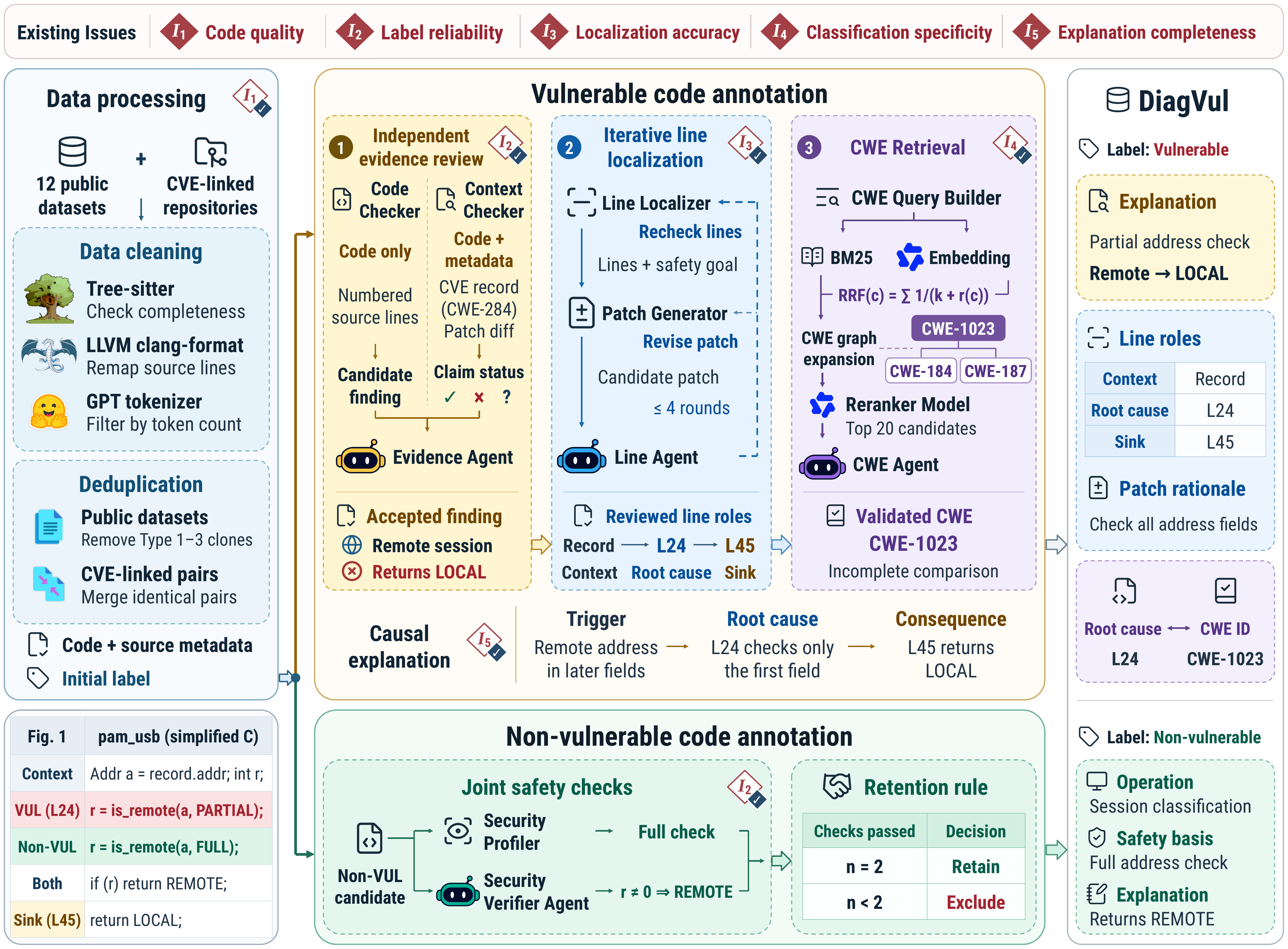}
  \caption{Overview of data curation and collaborative multi-agent annotation in \textbf{DiagVul}. Using the motivating vulnerability from Figure~\ref{fig:pam-usb-motivation}, specialized agents reconcile source artifacts against the code, verify causal line roles through iterative repair review, and bind the root-cause line to its specific CWE mechanism, while a complementary branch verifies safeguard coverage for non-vulnerable code.}
  \Description{Five issues across the top correspond to marked steps in the workflow. After data processing on the left, the upper branch reviews evidence, checks line roles, and assigns a CWE. The lower branch checks safeguards. The records on the right link root-cause line 24 to CWE-1023 in one variant and describe the full address check in the other.}
  \label{fig:diagvul}
\end{figure}

Both reliable diagnostic evaluation and fine-grained supervised fine-tuning require reference records that go beyond binary labels and locations derived from patches to establish verified links between root-cause statements and weakness mechanisms in code.
To resolve the five data and annotation deficiencies identified in Section~\ref{sec:introduction} (\hyperlink{issue-1}{\(I_1\)--\(I_5\)}), we construct \textbf{DiagVul} through an automated pipeline that integrates multi-stage corpus curation with a collaborative multi-agent annotation framework (Figure~\ref{fig:diagvul}).
Rather than inheriting unverified commit metadata or coarse advisory categories, our framework reconstructs causal execution paths from triggering conditions to security consequences, verifies each confirmed vulnerability's root-cause lines through iterative repair review, and links them to a specific CWE definition, while documenting active safeguards in non-vulnerable code to provide balanced causal supervision.

\subsection{Data Collection and Processing}
\label{sec:data-processing}

We collect C/C++ functions from 12 established vulnerability datasets (Devign~\cite{devign}, BigVul~\cite{bigvul}, CVEfixes~\cite{cvefixes}, CrossVul~\cite{crossvul}, ReVeal~\cite{reveal}, DiverseVul~\cite{diversevul}, SVEN~\cite{sven}, ReposVul~\cite{reposvul}, RealVul~\cite{realvul}, CASTLE~\cite{castle}, BenchVul~\cite{benchvul}, and SecVulEval~\cite{secvuleval}) and from upstream repository commits linked to recent CVEs~\cite{cve_list_v5}.
We do not use datasets such as PrimeVul~\cite{ding2025primevul} as separate sources because they draw all their vulnerability-fixing commits from the datasets we already include.
To eliminate incomplete fragments introduced by heuristic boundary extraction (\hyperlink{issue-1}{\(I_1\)}), we discard empty or lexically malformed inputs (e.g., unterminated string literals or block comments) and parse functions with Tree-sitter's C and C++ grammars, treating parsing as successful when either grammar produces a syntax tree with no errors or missing nodes.
Candidates exhibiting structural truncation, such as unbalanced braces or unmatched conditional compilation directives, are discarded, and non-vulnerable candidates must parse cleanly so safeguard coverage can be verified across complete control flows.
We then strip comments and blank lines, standardize code layout with \texttt{clang-format} while verifying that the token sequence remains invariant so source line references can be remapped accurately, and retain normalized functions spanning 100 to 100,000 GPT-2 tokens~\cite{radford2019gpt2} in the main collection.

\begin{samepage}
Aggregating functions across multiple benchmarks and repository histories inevitably introduces redundant code copies that risk data leakage between training and test sets.
We eliminate duplicates across three standard clone granularities~\cite{bellon2007clones,roy2009clones,svajlenko2016bigcloneeval}:
\begin{itemize}
  \item \textbf{Type-1} clones are identical except for whitespace, formatting, and comments.
  \item \textbf{Type-2} clones are syntactically identical after normalizing identifiers and literals.
  \item \textbf{Type-3} clones are syntactically similar but differ at the statement level.
\end{itemize}
\end{samepage}

Because comment removal and layout normalization canonicalize token spacing, we detect Type-1 clones directly via token-sequence hashing, consolidating commit pairs linked to CVEs when both pre-patch and post-patch versions match.
For parsed samples, we extend hashing to Type-2 clones by abstracting literals into syntactic categories and indexing distinct identifiers in order of first appearance to capture consistent renaming, supplemented by uniform placeholder substitution to catch inconsistent renaming.
To identify statement-level modifications in Type-3 clones, we represent consistently renamed token sequences as overlapping 5-gram sets, retrieve candidate pairs via locality-sensitive hashing, and estimate Jaccard similarity with MinHash under a minimum length ratio of 0.90 between the shorter and longer functions, enforcing a stricter similarity threshold for vulnerable candidates ($\ge 0.95$) than for non-vulnerable ones ($\ge 0.88$) so distinct vulnerabilities differing by localized edits remain separated.
Crucially, because a security patch often differs from its vulnerable counterpart by only a single guard or identifier change, Type-2 matches under uniform placeholders and Type-3 similar clones are merged strictly within the same initial class.
When exact Type-1 copies or consistently renamed Type-2 clones carry conflicting labels across sources, we retain the vulnerable candidate for verification against the code (Section~\ref{sec:label-verification}); within duplicate clusters sharing the same label, we select the representative with the richest metadata while preserving lineage mappings.

\subsection{Collaborative Vulnerability Annotation}
\label{sec:collaborative-annotation}
\label{sec:annotation-setup}

\textbf{DiagVul} pairs each function's binary label with structured diagnostic records designed to support both fine-grained evaluation and supervised fine-tuning.
Without an explicit causal link between locations and weakness categories, neither evaluation metrics nor training targets can distinguish genuine root-cause identification from predictions pointing to incidental statements or downstream consequences (Section~\ref{sec:motivation}).
Our collaborative workflow (Figure~\ref{fig:diagvul}, Algorithm~\ref{alg:annotation}) resolves this limitation by linking each confirmed vulnerability's causal line roles, repair rationale, and CWE classification within a unified diagnostic record, reconstructing the complete mechanism from trigger to consequence even when upstream commit messages summarize only the patch (\hyperlink{issue-5}{\(I_5\)}), and pairing non-vulnerable code with explicit safeguard records.

Prior studies on multi-agent reasoning~\cite{chen2024reconcile} and code generation~\cite{chen2026paircoder} show that combining diverse LLMs reduces correlated errors compared with homogeneous teams of equal size.
To scale multi-round causal analysis, repair synthesis, and CWE validation across more than 140,000 functions while balancing annotation accuracy with computational cost, we assign two open-weight coding models to analysis and generation roles and reserve a closed-source reasoning model for critical adjudication gates (\hyperref[sec:rq4-components]{RQ4}).
Specifically, Kimi K2.7 Code~\cite{moonshot2026kimik27code} executes multi-step context reconciliation, candidate patch synthesis, CWE validation, and safeguard profiling as the \emph{Context Checker}, \emph{Patch Generator}, \emph{CWE Agent}, \emph{Security Profiler}, and \emph{Security Verifier}.
MiniMax M3~\cite{minimax2026m3} provides a complementary perspective on code implementation for direct inspection and causal role assignment as the \emph{Code Checker} and \emph{Line Localizer}.
Finally, GPT-5.6 Terra~\cite{openai2026gpt56release} serves as the adjudicating \emph{Evidence Agent} and \emph{Line Agent} to resolve conflicting evidence and audit candidate repairs against safety invariants.

\begin{algorithm}[!htbp]
\caption{Constructing Reference Annotations for Detection and Diagnosis}
\label{alg:annotation}
\small\raggedright
\algfield{Input}{Code \(x\), initial label \(y_0\), and available source information \(M\)}
\algfield{Output}{A reference annotation, or \(\bot\) if no annotation is accepted}
\smallskip
\algstep{0}{\label{ln:negative}\textbf{if} \(y_0=\texttt{NOVUL}\) \textbf{then}}
\algstep{1}{Identify security-sensitive operations and verify safeguard coverage across reaching paths}
\algstep{1}{\textbf{if} joint safeguard verification fails \textbf{then return} \(\bot\)}
\algstep{1}{\label{ln:safeout}\textbf{return} \(x\), \texttt{NOVUL}, operation lines, protective lines, and safety explanation}
\algstep{0}{\textbf{end if}}
\algstep{0}{\label{ln:claims}\(V \gets\) vulnerabilities supported by code, established by reconciling code analysis with claims in \(M\)}
\algstep{0}{\label{ln:gate}\textbf{if} \(V=\varnothing\) \textbf{then return} \(\bot\)}
\algstep{0}{Assign causal line roles for \(V\) and formulate the safety invariants required for repair}
\algstep{0}{\label{ln:rounds}\textbf{for} \(r=1,\ldots,4\) \textbf{do}}
\algstep{1}{Synthesize or revise a candidate patch using prior feedback and audit the resulting code}
\algstep{1}{\textbf{if} the patch satisfies all safety invariants without introducing new path violations \textbf{then break}}
\algstep{1}{\label{ln:feedback}\textbf{if} an invariant remains violated \textbf{then} record the violating path and operation as feedback}
\algstep{1}{\textbf{else if} a distinct residual hazard emerges \textbf{then} localize its cause and specify its safety invariant}
\algstep{1}{\textbf{else return} \(\bot\)}
\algstep{0}{\textbf{end for}}
\algstep{0}{\textbf{if} no patch was accepted \textbf{then return} \(\bot\)}
\algstep{0}{\label{ln:map}Map the verified line roles back to the annotated code version \(x\)}
\algstep{0}{\label{ln:types}\textbf{for each} \(v\in V\) \textbf{do}}
\algstep{1}{Retrieve and rerank candidate CWE definitions from the causal explanation of \(v\)}
\algstep{1}{\(W_v \gets\) the most specific CWE substantiated by the root-cause evidence and mechanism of \(v\)}
\algstep{1}{\textbf{if} \(W_v\) is unresolved \textbf{then return} \(\bot\)}
\algstep{1}{\label{ln:link}\(A_v \gets\) line roles, causal explanation, repair rationale, and CWE assignment \(W_v\) for \(v\)}
\algstep{0}{\textbf{end for}}
\algstep{0}{\label{ln:record}\textbf{return} \(x\), \texttt{VUL}, the accepted repair, and \(\{A_v\}_{v\in V}\)}
\end{algorithm}

\subsubsection{Label Verification}
\label{sec:label-verification}

Vulnerability-fixing commits routinely modify helper routines or caller interfaces that harbor no security flaw themselves~\cite{croft2023dataquality,risse2025wrongexam,li2025cleanvul}.
To eliminate such false-positive source labels (\hyperlink{issue-2}{\(I_2\)}), our workflow retains a vulnerable candidate only when the function implementation substantiates a feasible execution path from triggering conditions to a concrete security impact.
The \emph{Code Checker} analyzes the numbered lines of the function directly to trace candidate vulnerability mechanisms, while the \emph{Context Checker} evaluates available advisory reports, prior line hints, and repair diffs against the code to separate edits relevant to security from incidental refactoring.
The \emph{Evidence Agent} then reconciles both analyses against the implementation, rejecting external claims blocked by active guards within the function while admitting confirmed vulnerabilities directly evidenced by the code (Algorithm~\ref{alg:annotation}, lines~\ref{ln:claims}--\ref{ln:gate}).

Establishing a reliable non-vulnerable reference similarly demands positive code evidence rather than the mere absence of a bug report.
For candidates initially labeled non-vulnerable, the \emph{Security Profiler} and \emph{Security Verifier} collaborate to catalog security-sensitive operations (such as buffer writes, pointer dereferences, and privilege checks) and trace whether active safeguards cover every execution path reaching them (lines~\ref{ln:negative}--\ref{ln:safeout}).
A function is retained only when both roles confirm comprehensive safeguard coverage, yielding structured records of the sensitive operations, protective lines, and safety rationale.

\subsubsection{Iterative Line Localization}
\label{sec:iterative-localization}

Developer diffs record where edits occurred rather than where a vulnerability originates; for example, inserting a missing validation guard adds new statements without touching the downstream operation that lacked protection (\hyperlink{issue-3}{\(I_3\)}).
Guided by the verified causal path, the \emph{Line Localizer} partitions statements relevant to the vulnerability into three mutually exclusive roles: \emph{root cause} marks the faulty expression, inadequate guard, or, when a required check is absent, the first unsafe use requiring protection; \emph{sink} designates a distinct downstream statement where the security consequence materializes (omitted when coinciding with the root cause); and \emph{context} captures supporting statements that establish reachability, bounds, or data dependencies.

Each proposed root cause implies a concrete safety invariant that a valid repair must enforce across all paths reaching the unsafe operation.
To verify at scale that the annotated locations genuinely govern the vulnerability, our workflow couples causal localization with iterative repair review (Algorithm~\ref{alg:annotation}, lines~\ref{ln:rounds}--\ref{ln:map}).
Conditioned on the annotated lines and their implied safety invariant, the \emph{Patch Generator} synthesizes a targeted local repair, and the \emph{Line Agent} audits the code before and after patching to verify that the modification enforces the invariant across visible paths, preserves existing control-flow logic, and introduces no new security flaws.
When a candidate patch fails audit, structured review feedback distinguishes an incomplete fix, for which it pinpoints the remaining violating path to guide the next patch revision, from a distinct residual risk, which prompts the \emph{Line Localizer} to refine the causal locations and safety invariants before further patching.
Candidates must pass repair audit within four rounds, after which the verified line roles are mapped back to the annotated function alongside both the causal explanation and the repair rationale.

\subsubsection{CWE Retrieval}
\label{sec:cwe-retrieval-validation}

Separating root causes from downstream consequences is equally critical for precise weakness attribution (\hyperlink{issue-4}{\(I_4\)}): in Section~\ref{sec:motivation}, the downstream impact reflects improper access control (CWE-284), whereas the root-cause omission of three address fields specifically constitutes an incomplete comparison (CWE-1023).
Following MITRE's root-cause mapping guidelines~\cite{mitre2024rootcause}, we index the 842 entries designated \emph{Allowed} or \emph{Allowed-with-Review} in CWE~4.20~\cite{mitre_cwe420} and formulate two complementary queries from each verified vulnerability, deliberately excluding raw code and upstream CWE tags so coarse source labels cannot bias candidate selection.
Lexical retrieval via BM25~\cite{robertson2009bm25} matches mechanism summaries and technical keywords against CWE definitions, while dense retrieval via \mbox{Qwen3-Embedding-0.6B}~\cite{zhang2025qwen3embedding} ranks definitions by cosine similarity against the full causal explanation and the rationales for the root cause and sink.
We combine the top 50 candidates from each channel via reciprocal rank fusion~\cite{cormack2009rrf}.

Because adjacent nodes in the CWE taxonomy describe related mechanisms at differing levels of abstraction, we expand the top 20 fused entries with their immediate parents and children in the Research Concepts hierarchy (View-1000) and score the expanded pool (up to 80 candidates) against the semantic query using \mbox{Qwen3-Reranker-4B}~\cite{zhang2025qwen3embedding}.
The \emph{CWE Agent} then evaluates the 20 highest-scoring definitions and their official mapping notes against the code evidence at the root-cause lines with CWE identifiers anonymized and retrieval scores hidden, selecting a child entry over its parent only when the implementation substantiates the child's stricter conditions.
Finally, we restore the selected CWE identifier and bind both the classification and its validation rationale directly to the verified root-cause lines in the diagnostic record (Algorithm~\ref{alg:annotation}, line~\ref{ln:link}).

\subsection{Dataset Partitioning and Manual Verification}
\label{sec:partitioning}

Because patched versions of vulnerable functions frequently appear elsewhere in public benchmarks as non-vulnerable code, random splitting would leak ground-truth repairs of test cases into training.
We construct an undirected lineage graph linking paired vulnerable and fixed functions from the same commit, exact matches between accepted repairs and non-vulnerable functions, and high-similarity near-clones carrying different labels, resolving deduplicated records to their retained representatives.
Each connected component is assigned intact to a single split, producing an 80/10/10 partition of the pre-2026 corpus across Train, Validation, and Test.
To evaluate temporal generalization to newly disclosed vulnerabilities (\hyperref[sec:rq3-generalization]{RQ3}), we construct Test-Fresh independently from commits linked to CVEs published from February to August 2026.
We then deduplicate it against all three primary partitions.

To assess annotation quality (\hyperref[sec:rq1-benchmark]{RQ1}), we use stratified random sampling by vulnerability label to select 4,510 functions, including 2,590 vulnerable and 1,920 non-vulnerable functions.
Three doctoral researchers, each with at least two years of experience in software vulnerability analysis, conduct the manual verification.
Two reviewers first inspect each function independently with all framework outputs concealed, then evaluate the annotations against their initial analysis and standard C/C++ semantics, while the third researcher adjudicates disagreements.
Reviewers verify binary labels across both classes; for vulnerable functions, they confirm that the annotated lines form a complete set of accurate causal roles without unrelated lines, that the assigned CWE captures the root-cause mechanism at an appropriate specificity with valid mapping status, and that every causal link in the explanation is supported by the code.
For non-vulnerable functions, reviewers confirm that the documented safeguards genuinely protect the sensitive operations.

\section{Experimental Design}
\label{sec:experimental-design}
\subsection{Research Questions}
\label{sec:research-questions}

Our empirical evaluation investigates four research questions.

\smallskip
\noindent\textbf{RQ1: What are the main characteristics of DiagVul, and how well do current LLMs perform on it?}
Real-world vulnerability corpora exhibit pronounced class imbalance and long-tailed weakness distributions, where aggregate detection metrics can be dominated by prevalent bug patterns while obscuring diagnostic failures.
We characterize \textbf{DiagVul}'s structural composition, manual verification quality, and project and CWE distributions, establishing a comprehensive benchmark across ten open-weight and closed-source LLMs alongside fine-tuned models on both binary detection and fine-grained diagnosis.

\smallskip
\noindent\textbf{RQ2: To what extent does binary detection performance reflect LLMs' ability to diagnose vulnerabilities?}
Conventional benchmarks equate a positive alert on a vulnerable function with true vulnerability recognition, implicitly assuming that stronger binary detectors also identify where and why a vulnerability arises.
Motivated by the disconnect between correct labels and flawed attributions in Section~\ref{sec:motivation}, we examine whether higher binary detection scores genuinely translate into accurate root-cause and CWE diagnosis—or whether requiring an exact diagnostic match overturns the rankings of both models and supervision strategies.

\smallskip
\noindent\textbf{RQ3: How well do the benefits of fine-tuning on DiagVul generalize across weakness types and to recently disclosed vulnerabilities?}
Gains measured on an in-distribution test split can stem primarily from fitting frequent weakness templates rather than acquiring transferable diagnostic capabilities.
Using Qwen3.5-9B, we examine whether fine-tuning improvements extend consistently from common CWEs to long-tail and unseen weakness categories, and whether they transfer temporally to newly disclosed vulnerabilities in Test-Fresh.

\smallskip
\noindent\textbf{RQ4: What are the contributions of individual components in our multi-agent annotation framework?}
End-to-end audit pass rates alone do not reveal how heterogeneous model coordination, counterfactual repair feedback, and hybrid CWE retrieval individually shape annotation accuracy and computational efficiency.
Through controlled ablations on audited cohorts, we quantify the distinct contribution of each architectural component in our annotation pipeline.

\subsection{Evaluation Tasks and Matching Criteria}
\label{sec:matching-criteria}

We evaluate binary vulnerability detection on the Test partition and vulnerability diagnosis on vulnerable test samples.
Because vulnerable functions constitute a small minority in real-world codebases~\cite{realvul,ding2025primevul} (roughly one in ten samples in \textbf{DiagVul}), majority-skewed metrics such as overall accuracy and positive-class F1 can obscure high false-positive rates and distort model comparisons~\cite{yao2021biased,ding2025primevul}.
For detection, we therefore report Matthews correlation coefficient (MCC)~\cite{yao2021biased}, threshold-independent average precision (AP)~\cite{sklearn_average_precision}, balanced accuracy (BAcc, the mean recall across both classes), precision, and recall.
To reflect practical triage where false alarms must remain strictly bounded to prevent alert fatigue~\cite{ding2025primevul}, we also report TPR@$r$, the recall achieved under a false-positive rate not exceeding $r$ (e.g., $1\%$ or $5\%$).

For diagnosis, models output up to ten ranked evidence lines and three ranked CWE identifiers for each predicted vulnerability, scored uniformly against the same reference annotations (non-\texttt{VUL} or malformed outputs receive zero credit).
We evaluate component-level localization using Line Hits@$k$ (denoted Line@$k$ or L@$k$, $k \in \{5, 10\}$), the mean number of reference lines recovered among the top $k$ predicted lines, and Line F1 (L-F1), the sample-averaged harmonic mean of exact-match line precision and role-weighted recall (with total role weights of $1$, $1$, and $0.5$ for root-cause, sink, and context roles, respectively).
Component-level weakness classification is measured via CWE Hits@$k$ (CWE@$k$ or C@$k$, $k \in \{1, 3\}$), the percentage of vulnerable samples whose exact reference CWE appears within the top $k$ predictions.

Because separate component scores cannot verify whether a model links the right root cause to the right weakness mechanism within a single prediction, we define \emph{Diagnosis Rate} (DR) as the percentage of vulnerable samples for which a single response flags the code as vulnerable, matches at least one reference root-cause line, and ranks the corresponding reference CWE first (Section~\ref{sec:methodology}).
Complementarily, DR@$r$ measures the diagnosis rate achieved under a false-positive rate not exceeding $r$.

\subsection{Experimental Setup}
\label{sec:experimental-setup}

\noindent\textbf{Models.}
We benchmark ten LLMs spanning diverse model families and parameter scales.
Our seven open-weight baselines comprise four code-specialized models—DeepSeek-Coder-V2-Lite~\cite{deepseek2024coderv2}, Devstral-Small-2-24B~\cite{mistral2025devstralsmall2}, Qwen2.5-Coder-7B~\cite{hui2024qwen25coder}, and Qwen3-Coder-30B-A3B~\cite{qwen3technicalreport}—and three general-purpose models: Llama-3.1-8B~\cite{grattafiori2024llama3}, Qwen3.5-9B~\cite{qwen2026qwen35}, and Qwen3.6-27B~\cite{qwen2026qwen36}.
Alongside these open-weight baselines, we evaluate three frontier closed-source models: GPT-5.6 Sol~\cite{openai2026gpt56}, GPT-6.1 Sol~\cite{openai2026gpt61}, and Grok-4.5~\cite{spacexai2026grok45}.

\smallskip
\noindent\textbf{Fine-tuning and inference configuration.}
To equip open-weight models for both detection and diagnosis, we fine-tune Qwen3.5-9B and Llama-3.1-8B (\textbf{DiagVul-FT}) on line-numbered code from the \textbf{DiagVul} training partition via a two-stage fine-grained supervision strategy (\emph{FG w/ Expl.} $\rightarrow$ \emph{FG w/o Expl.}).
The first stage (\emph{FG w/ Expl.}) trains on full diagnostic records—predicting vulnerability labels, causal evidence lines, CWE types, and causal explanations for vulnerable code alongside protective lines and safety explanations for non-vulnerable code—to ground model representations in explicit vulnerability and safeguard mechanisms.
The second stage (\emph{FG w/o Expl.}) trains on a class-balanced subset of Train without explanation fields, focusing the model on directly predicting vulnerability labels and, for vulnerable code, the corresponding line numbers and CWE types.
Across all fine-tuning experiments, we train for two epochs per stage on 8 NVIDIA A100 40GB GPUs using LoRA~\cite{hu2022lora} with rank 16, BF16 precision, and a 114K-token context budget, applying peak learning rates of $10^{-4}$ and $5 \times 10^{-5}$ in the first and second stages, respectively.
For local inference, we set temperature to 0 and top-$p$ to 1, disabling thinking mode wherever supported to maintain consistency between fine-tuning and evaluation.

\section{Results and Analysis}
\label{sec:results}
\subsection{RQ1: Dataset Characteristics and LLM Performance on DiagVul}
\label{sec:rq1-benchmark}
\label{sec:data-quality-distribution}

\begin{figure}[!htbp]
  \begin{minipage}{\linewidth}
  \centering
  \captionsetup[subfigure]{skip=3pt}
  \setlength{\datasetPanelHeight}{0.26\linewidth}
  \begin{subfigure}[t]{0.575\linewidth}
    \centering
    \includegraphics[height=\datasetPanelHeight]{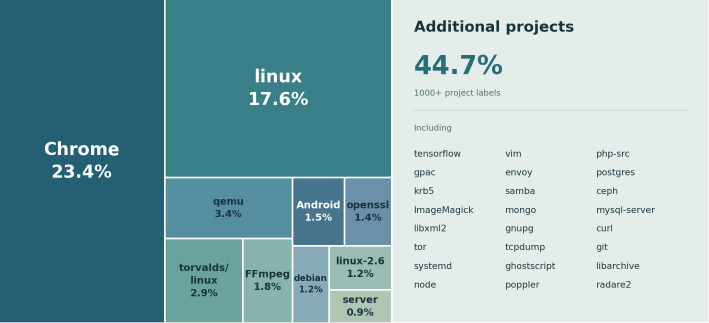}
    \caption{Project distribution}
    \label{fig:project-distribution}
  \end{subfigure}\hfill
  \begin{subfigure}[t]{0.385\linewidth}
    \centering
    \includegraphics[trim=0 36bp 0 0,clip,height=\datasetPanelHeight]{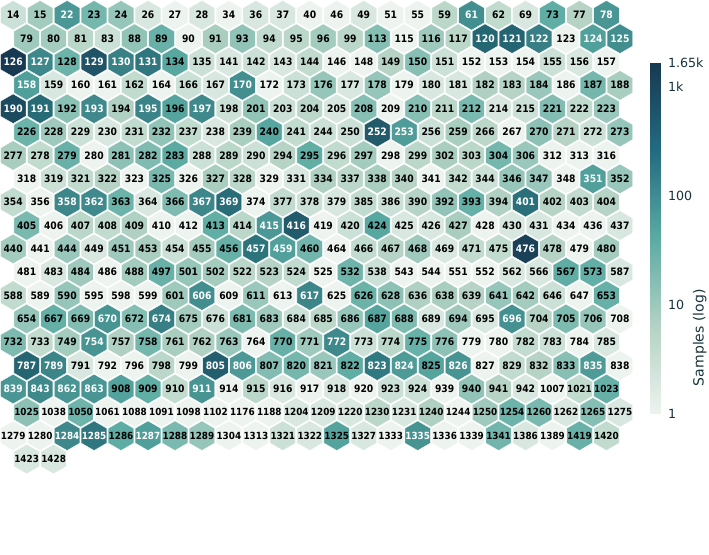}
    \caption{CWE distribution (CWE IDs)}
    \label{fig:cwe-distribution}
  \end{subfigure}

  \caption{Project and CWE distributions of DiagVul. Hexagons are
  labeled with CWE identifiers; colors show vulnerable-sample counts
  on a logarithmic scale.}
  \label{fig:dataset-distributions}
  \Description{Equally tall panels show project shares on the left and
  a CWE hexagonal atlas on the right, separated by a clear horizontal
  gap. Each hexagon is labeled with its CWE identifier, and a vertical
  color scale gives vulnerable-sample counts on a logarithmic scale.}
  \end{minipage}
\end{figure}

\textbf{DiagVul} comprises 140,140 C/C++ functions spanning 1,796 distinct project labels, of which 14,148 (10.1\%) are vulnerable—maintaining a realistic, roughly 1:9 positive-to-negative ratio across all four partitions, from 9.2\% in Test to 10.6\% in Test-Fresh (Table~\ref{tab:dataset-distribution}(a)).
While major systems codebases such as \texttt{Chrome} and \texttt{linux} contribute 40.9\% of the corpus, the remaining majority spans a broad diversity of open-source projects (Figure~\ref{fig:dataset-distributions}(a)).
Across vulnerable functions, weakness types follow a pronounced long-tail distribution over 439 CWE categories (Figure~\ref{fig:dataset-distributions}(b)): the 15 most prevalent categories account for 54.5\% of vulnerable samples, whereas more than half of all categories (225 of 439) appear in five or fewer samples, preventing models from succeeding merely by memorizing a small set of frequent bug patterns.
Manual verification confirms the high fidelity of the reference annotations supporting this benchmark (Table~\ref{tab:annotation-quality}(b)): prior to adjudication, the two independent reviewers reached complete agreement across every annotated field on 87.67\% of audited functions, and final verification exceeds 90\% across binary labels, complete causal line sets, CWE assignments, and explanations.

\begin{table}[!htbp]
  \begingroup
  \caption{Partition statistics and manual verification results for DiagVul.}
  \label{tab:annotation-quality}
  \label{tab:dataset-distribution}
  \centering
  \begingroup
  \vcrqtablestyle
  \fontsize{8}{9.2}\selectfont
  \setlength{\tabcolsep}{3pt}
  \renewcommand{\arraystretch}{1.08}
  \begin{minipage}[t]{0.53\linewidth}
    \vspace{0pt}
    \strut\textbf{(a) Partition statistics}\par\vspace{3pt}
    \begin{tabular*}{\linewidth}{@{\extracolsep{\fill}}lrrrr@{}}
      \toprule
      \textbf{Partition} & \vcth{Vulnerable} & \vcth{Non-vulnerable}
      & \vcth{Total} & \vcth{CWEs} \\
      \midrule
      Train      & 11,412 & 99,748  & 111,160 & 438 \\
      Validation & 1,314  & 12,458  & 13,772  & 295 \\
      Test       & 1,263  & 12,443  & 13,706  & 280 \\
      Test-Fresh & 159    & 1,343   & 1,502   & 68 \\
      \textbf{Total} & \textbf{14,148} & \textbf{125,992} &
      \textbf{140,140} & \textbf{439} \\
      \bottomrule
    \end{tabular*}
  \end{minipage}\hfill
  \begin{minipage}[t]{0.45\linewidth}
    \vspace{0pt}
    \strut\textbf{(b) Manual verification}\par\vspace{3pt}
    \begin{tabular*}{\linewidth}{@{\extracolsep{\fill}}lr@{}}
      \toprule
      \textbf{Verification outcome} & \vcth{Rate (\%)} \\
      \midrule
      Labels verified & 99.40 ($n=4{,}510$) \\
      Line annotations verified & 94.56 ($n=2{,}590$) \\
      CWE annotations verified & 90.27 ($n=2{,}590$) \\
      Vulnerability rationales supported & 98.11 ($n=2{,}590$) \\
      Safety rationales supported & 95.63 ($n=1{,}920$) \\
      \bottomrule
    \end{tabular*}
  \end{minipage}
  \endgroup
\endgroup

\end{table}

Against this realistic class imbalance, off-the-shelf open-weight LLMs exhibit markedly different prediction patterns in binary detection (Table~\ref{tab:rq1-benchmark}).
At one extreme, Llama-3.1-8B flags nearly every function as vulnerable (98.87\% recall at 9.46\% precision), yielding near-random correlation (0.044 MCC); at the other, code-specialized models such as DeepSeek-Coder-V2-Lite and Qwen2.5-Coder-7B default conservatively toward \texttt{NOVUL}, preserving precision (42.98\% for DeepSeek-Coder-V2-Lite) while missing over 92\% of actual vulnerabilities.
Larger models calibrate this trade-off more effectively: Qwen3.6-27B leads open-weight baselines (0.278 MCC, 38.46\% AP), while closed-source GPT-6.1 Sol achieves the strongest overall binary discrimination (0.454 MCC, 82.77\% BAcc).

\begin{table}[!htbp]
  \caption{LLM performance on DiagVul. We evaluate binary detection on the full test set and
  diagnosis on vulnerable samples. We report the mean over three runs for every model.
  All scores are percentages except MCC and L@$k$ (mean number of matched lines).}
  \label{tab:rq1-benchmark}
  \centering
  \vcperformancetablestyle
  \vccenteredcells[\vcscorefont]{19.7pt}
  \definecolor{VulGain}{HTML}{005826}
  \newcommand{\vcgain}{\rlap{\raisebox{3.1pt}[0pt][0pt]{\scalebox{0.60}[0.49]{\textcolor{VulGain}{\boldmath$\uparrow$}}}}}
  \setlength{\tabcolsep}{0.2pt}
  \begin{tabular*}{\linewidth}{@{\extracolsep{\fill}}>{\vcperformancefont}l!{\hspace{1.4pt}}%
    *{6}{c}!{\hspace{2.5pt}}*{2}{>{\vccenteredcells[\vcscorefont]{17pt}}c}%
    *{3}{c!{\hspace{1pt}}}cc@{}}
    \toprule
    \multicolumn{1}{@{}l}{\multirow{2}{*}[-2.7pt]{\vcperformancefont\textbf{Model}}} &
    \multicolumn{6}{c}{\textbf{Binary vulnerability detection}} &
    \multicolumn{7}{c@{}}{\textbf{Vulnerability diagnosis}} \\
    \cmidrule(lr){2-7}\cmidrule(l){8-14}
    & \textbf{MCC} & \textbf{AP} & \textbf{BAcc} & \textbf{Prec.} & \textbf{Rec.} & \textbf{TPR@5\%}
    & \textbf{L@5} & \textbf{L@10} & \textbf{L-F1}
    & \textbf{C@1} & \textbf{C@3} & \textbf{DR} & \textbf{DR@5\%} \\
    \midrule
    \multicolumn{14}{@{}l}{\vcgrouplabel{Open-weight models}} \\
    DeepSeek-Coder-V2-Lite
      & \vcscore{0.148} & \vcscore{22.52} & \vcscore{53.19} & \vcshade{VulBestBG}{\textbf{42.98}} & \vcscore{7.36} & \vcscore{20.69}
      & \vcscore{0.35} & \vcscore{0.38} & \vcscore{10.18}
      & \vcscore{0.77} & \vcscore{2.35} & \vcscore{0.18} & \vcscore{0.05} \\
    Devstral-Small-2-24B
      & \vcscore{0.160} & \vcscore{18.32} & \vcscore{63.28} & \vcscore{15.30} & \vcscore{60.62} & \vcscore{15.47}
      & \vcscore{0.54} & \vcscore{0.57} & \vcscore{16.08}
      & \vcscore{2.74} & \vcscore{5.41} & \vcscore{1.43} & \vcscore{0.55} \\
    Qwen2.5-Coder-7B
      & \vcscore{0.013} & \vcscore{13.85} & \vcscore{50.18} & \vcscore{13.47} & \vcscore{1.06} & \vcscore{10.61}
      & \vcscore{0.00} & \vcscore{0.00} & \vcscore{0.04}
      & \vcscore{0.00} & \vcscore{0.00} & \vcscore{0.00} & \vcscore{0.00} \\
    Qwen3-Coder-30B-A3B
      & \vcscore{0.206} & \vcscore{22.55} & \vcscore{67.53} & \vcscore{16.26} & \vcscore{73.45} & \vcscore{20.96}
      & \vcscore{0.12} & \vcscore{0.14} & \vcscore{3.03}
      & \vcscore{1.43} & \vcscore{2.03} & \vcscore{1.24} & \vcscore{1.21} \\
    Qwen3.6-27B
      & \vcscore{0.278} & \vcscore{38.46} & \vcscore{72.78} & \vcscore{20.40} & \vcscore{75.46} & \vcscore{37.90}
      & \vcscore{0.73} & \vcscore{0.79} & \vcscore{17.68}
      & \vcscore{8.00} & \vcscore{11.16} & \vcscore{6.36} & \vcscore{4.41} \\
    \addlinespace[2pt]
    Llama-3.1-8B (Base)
      & \vcscore{0.044} & \vcscore{15.17} & \vcscore{51.43} & \vcscore{9.46} & \vcshade{VulBestBG}{\textbf{98.87}} & \vcscore{11.03}
      & \vcscore{0.23} & \vcscore{0.26} & \vcscore{5.85}
      & \vcscore{0.98} & \vcscore{1.98} & \vcscore{0.16} & \vcscore{0.08} \\
    \textbf{Llama-3.1-8B (DiagVul-FT)}
      & \vcscore{0.181} & \vcscore{50.16} & \vcscore{64.29} & \vcscore{12.62} & \vcscore{96.23} & \vcscore{52.73}
      & \vcscore{0.48\vcgain} & \vcscore{0.53\vcgain} & \vcscore{11.78\vcgain}
      & \vcscore{7.60\vcgain} & \vcscore{11.69\vcgain} & \vcscore{5.86\vcgain} & \vcscore{3.93\vcgain} \\
    \addlinespace[2pt]
    Qwen3.5-9B (Base)
      & \vcscore{0.210} & \vcscore{20.64} & \vcscore{64.86} & \vcscore{20.96} & \vcscore{48.14} & \vcscore{16.89}
      & \vcscore{0.17} & \vcscore{0.18} & \vcscore{5.40}
      & \vcscore{1.98} & \vcscore{3.30} & \vcscore{1.56} & \vcscore{0.84} \\
    \textbf{Qwen3.5-9B (DiagVul-FT)}
      & \vcscore{0.297} & \vcshade{VulBestBG}{\textbf{60.00}} & \vcscore{75.50} & \vcscore{19.00} & \vcscore{89.92} & \vcshade{VulBestBG}{\textbf{57.38}}
      & \vcscore{1.15\vcgain} & \vcscore{1.25\vcgain} & \vcscore{28.69\vcgain}
      & \vcshade{VulBestBG}{\textbf{20.80}\vcgain} & \vcscore{27.37\vcgain} & \vcscore{17.45\vcgain} & \vcshade{VulBestBG}{\textbf{13.70}\vcgain} \\
    \midrule
    \multicolumn{14}{@{}l}{\vcgrouplabel{Closed-source models}} \\
    GPT-5.6 Sol
      & \vcscore{0.311} & \vcscore{\textemdash} & \vcscore{74.98} & \vcscore{22.47} & \vcscore{76.88} & \vcscore{\textemdash}
      & \vcscore{1.07} & \vcscore{1.10} & \vcscore{31.79}
      & \vcscore{13.78} & \vcscore{23.99} & \vcscore{11.88} & \vcscore{\textemdash} \\
    GPT-6.1 Sol
      & \vcshade{VulBestBG}{\textbf{0.454}} & \vcscore{\textemdash} & \vcshade{VulBestBG}{\textbf{82.77}} & \vcscore{33.55} & \vcscore{82.03} & \vcscore{\textemdash}
      & \vcscore{1.17} & \vcscore{1.18} & \vcshade{VulBestBG}{\textbf{36.76}}
      & \vcscore{20.11} & \vcshade{VulBestBG}{\textbf{28.82}} & \vcshade{VulBestBG}{\textbf{17.97}} & \vcscore{\textemdash} \\
    Grok-4.5
      & \vcscore{0.365} & \vcscore{\textemdash} & \vcscore{78.33} & \vcscore{26.07} & \vcscore{79.57} & \vcscore{\textemdash}
      & \vcshade{VulBestBG}{\textbf{1.29}} & \vcshade{VulBestBG}{\textbf{1.33}} & \vcscore{34.84}
      & \vcscore{15.36} & \vcscore{20.98} & \vcscore{14.09} & \vcscore{\textemdash} \\
    \bottomrule
  \end{tabular*}\par
  \vctablenotestyle
  \textbf{Note:} L@$k$ and C@$k$ denote Line Hits@$k$ and CWE Hits@$k$, respectively. L-F1 denotes Line F1 and DR denotes Diagnosis Rate.
  The best score in each column is bold and shaded green. \textcolor{VulGain}{\boldmath$\uparrow$} indicates an improvement over the corresponding base model on a diagnosis metric. Dashes indicate missing class scores for AP, TPR@5\%, and DR@5\%.\par
\end{table}

Moving from binary detection to vulnerability diagnosis exposes a substantial performance gap across all ten off-the-shelf baselines.
Even models with high detection recall struggle to pinpoint causal code locations or specific weakness mechanisms: Qwen3-Coder-30B-A3B flags 73.45\% of vulnerable functions in binary detection yet drops to 3.03\% on Line F1 and 1.24\% on DR, and every open-weight baseline scores below 18\% on Line F1 and at most 8.00\% on CWE Hits@1.
Frontier closed-source models localize vulnerable statements substantially better (31.79\%--36.76\% Line F1, with Grok-4.5 matching 1.29 reference lines in L@5), yet fine-grained CWE attribution remains a major bottleneck across all 280 test categories: even GPT-6.1 Sol ranks the exact reference CWE first in only 20.11\% of vulnerable functions, with a DR of 17.97\%.

Two-stage fine-tuning on \textbf{DiagVul} substantially improves vulnerability localization and CWE classification for both open-weight backbones.
For Llama-3.1-8B, DR increases from 0.16\% to 5.86\%.
The improvements are particularly pronounced for Qwen3.5-9B, whose AP nearly triples from 20.64\% to 60.00\% and whose Line F1 increases more than fivefold from 5.40\% to 28.69\%.
Its CWE Hits@1 reaches 20.80\%, the highest among all evaluated models, including GPT-6.1 Sol.
Together, these improvements bring its DR to 17.45\%, approaching the 17.97\% achieved by GPT-6.1 Sol.
Evaluating under a practical 5\% false-positive cap further distinguishes genuine diagnostic competence from high-volume alerting: although fine-tuned Llama-3.1-8B detects more vulnerabilities at 5\% FPR than the 27B Qwen3.6-27B baseline (52.73\% vs.\ 37.90\% TPR@5\%), its coarser localization yields a lower DR@5\% (3.93\% vs.\ 4.41\%).
By contrast, fine-tuned Qwen3.5-9B leads all open-weight models on both triage sensitivity and diagnostic precision, detecting 57.38\% of vulnerabilities and accurately diagnosing 13.70\% within a 5\% false-alarm budget.
\FloatBarrier

\begin{rqanswer}
\textbf{Answer to RQ1:}
\textbf{DiagVul} contains 140,140 C/C++ functions with fine-grained annotations linking root-cause lines to weakness types across 439 CWE categories.
Even GPT-6.1 Sol, the strongest binary detector, achieves a Line F1 of only 36.76\% and ranks the correct CWE first for about one in five vulnerable functions.
Pinpointing the lines responsible for a vulnerability thus remains challenging for current LLMs.
Our two-stage fine-tuning on \textbf{DiagVul} improves localization and CWE classification for both Llama-3.1-8B and Qwen3.5-9B.
Qwen3.5-9B reaches a diagnosis rate of 17.45\%, approaching the performance of closed-source models.
\end{rqanswer}

\FloatBarrier
\subsection{RQ2: Binary Detection Scores as Indicators of Diagnostic Ability}
\label{sec:rq2-matching}

To test whether optimizing for binary detection inherently cultivates diagnostic understanding or merely sharpens surface-level alerting, we hold the Qwen3.5-9B backbone fixed and compare six single- and two-stage supervision strategies on \textbf{DiagVul} Test (Table~\ref{tab:rq2-supervision}), querying every fine-tuned variant for both binary verdicts and structured diagnoses.
Across single-stage variants, models are supervised with binary labels alone (\emph{Label only}), fine-grained targets comprising labels, causal lines, and CWE types without explanations (\emph{FG w/o Expl.}), or complete diagnostic records including causal and safety explanations (\emph{FG w/ Expl.}).
Motivated by evidence that explicit reasoning traces aid function-level vulnerability analysis~\cite{weyssow2025r2vul,chen2026cotvd} while targeted supervised fine-tuning aligns code LLMs with concise downstream predictions~\cite{pornprasit2024finetuning}, our two-stage variants initialize from either \emph{Label only} or \emph{FG w/ Expl.} and transition to \emph{FG w/o Expl.} on the same class-balanced subset of the original training split (22,824 examples if reconstructed from the released split); as an equal-compute control, \emph{Label only} $\rightarrow$ \emph{Label only} continues binary training under identical initialization, sample order, optimizer schedule, and update steps.

\begin{table}[!htbp]
  \caption{Qwen3.5-9B performance on DiagVul under different fine-tuning strategies.
  Results are three-run means. All scores are percentages except L@5 (mean number of matched lines).}
  \label{tab:rq2-supervision}
  \centering
  \vcperformancetablestyle
  \begin{tabular*}{\linewidth}{@{\extracolsep{\fill}}%
    >{\vcperformancefont}l@{\extracolsep{0pt}\hspace{4pt}}c@{\hspace{4pt}}>{\vcperformancefont}l@{\extracolsep{\fill}\hspace{5pt}}%
    cccc!{\hspace{2.5pt}}*{6}{c}@{}}
    \toprule
    \multicolumn{3}{@{}l}{\multirow{2}{*}[-2.7pt]{\vcperformancefont\textbf{Fine-tuning strategy}}} &
    \multicolumn{4}{c}{\textbf{Binary vulnerability detection}} &
    \multicolumn{6}{c@{}}{\textbf{Vulnerability diagnosis}} \\
    \cmidrule(lr){4-7}\cmidrule(l){8-13}
    \multicolumn{3}{l}{}
    & \textbf{AP} & \textbf{BAcc} & \textbf{TPR@1\%} & \textbf{TPR@5\%}
    & \textbf{L@5} & \textbf{L-F1} & \textbf{C@1} & \textbf{DR} & \textbf{DR@1\%} & \textbf{DR@5\%} \\
    \midrule
    \multicolumn{3}{@{}l}{\vcperformancefont Qwen3.5-9B (Base)}
      & \vcscore{20.64} & \vcscore{64.86} & \vcscore{4.04} & \vcscore{16.89}
      & \vcscore{0.17} & \vcscore{5.40} & \vcscore{1.98}
      & \vcscore{1.56} & \vcscore{0.34} & \vcscore{0.84} \\
    \multicolumn{3}{@{}l}{\vcperformancefont Label only}
      & \vcshade{VulBestBG}{\textbf{70.59}} & \vcscore{76.57} & \vcshade{VulBestBG}{\textbf{49.09}} & \vcshade{VulBestBG}{\textbf{68.36}}
      & \vcscore{0.58} & \vcscore{16.57} & \vcscore{6.04}
      & \vcscore{5.15} & \vcscore{4.46} & \vcscore{5.01} \\
    \multicolumn{3}{@{}l}{\vcperformancefont FG w/o Expl.}
      & \vcscore{64.29} & \vcscore{75.96} & \vcscore{41.09} & \vcscore{60.49}
      & \vcscore{0.75} & \vcscore{18.38} & \vcscore{14.52}
      & \vcscore{12.11} & \vcshade{VulBestBG}{\textbf{9.03}} & \vcscore{11.67} \\
    \multicolumn{3}{@{}l}{\vcperformancefont FG w/ Expl.}
      & \vcscore{53.20} & \vcscore{77.70} & \vcscore{28.56} & \vcscore{51.28}
      & \vcscore{0.81} & \vcscore{19.35} & \vcscore{13.49}
      & \vcscore{10.72} & \vcscore{6.04} & \vcscore{9.16} \\
    Label only & $\rightarrow$ & Label only
      & \vcscore{69.09} & \vcshade{VulBestBG}{\textbf{82.66}} & \vcscore{45.34} & \vcscore{66.32}
      & \vcscore{0.69} & \vcscore{19.90} & \vcscore{6.60}
      & \vcscore{5.44} & \vcscore{3.93} & \vcscore{5.12} \\
    Label only & $\rightarrow$ & FG w/o Expl.
      & \vcshade{VulSecondBG}{69.40} & \vcshade{VulSecondBG}{80.94} & \vcshade{VulSecondBG}{46.37} & \vcshade{VulSecondBG}{67.19}
      & \vcshade{VulSecondBG}{1.09} & \vcshade{VulSecondBG}{27.49} & \vcshade{VulSecondBG}{17.39}
      & \vcshade{VulSecondBG}{13.33} & \vcscore{8.68} & \vcshade{VulSecondBG}{11.80} \\
    \textbf{FG w/ Expl.} & $\rightarrow$ & \textbf{FG w/o Expl.}
      & \vcscore{60.00} & \vcscore{75.50} & \vcscore{34.55} & \vcscore{57.38}
      & \vcshade{VulBestBG}{\textbf{1.15}} & \vcshade{VulBestBG}{\textbf{28.69}} & \vcshade{VulBestBG}{\textbf{20.80}}
      & \vcshade{VulBestBG}{\textbf{17.45}} & \vcshade{VulSecondBG}{8.95} & \vcshade{VulBestBG}{\textbf{13.70}} \\
    \bottomrule
  \end{tabular*}\par
  \vctablenotestyle
  \textbf{Note:} Fine-grained (FG) targets include labels and, for vulnerable code, lines and a CWE type, with or without explanations (Expl.). Arrows separate stages. The last row is DiagVul-FT.
  Dark and light green mark the best and second-best scores in each column. Metric abbreviations follow Table~\ref{tab:rq1-benchmark}.\par
\end{table}

Table~\ref{tab:rq2-supervision} reveals a discrepancy between binary detection and diagnostic performance rankings.
Single-stage \emph{Label only} achieves the highest AP (70.59\%) and detects the largest share of vulnerabilities under both 1\% and 5\% false-positive caps (49.09\% and 68.36\%), yet ranks last among all fine-tuned strategies in Diagnosis Rate (5.15\%).
Even doubling its training updates (\emph{Label only} $\rightarrow$ \emph{Label only}) pushes balanced accuracy to 82.66\% while leaving DR virtually unchanged at 5.44\%.
Binary cross-entropy rewards any statistical correlate—such as risky API names or pointer density—that separates vulnerable functions from benign ones without teaching the model where the flaw originates or which weakness mechanism it instantiates.

Comparing the fine-grained variants clarifies how explanation supervision shapes representation learning.
In single-stage training, \emph{FG w/ Expl.} more than doubles DR over \emph{Label only} (10.72\% vs.\ 5.15\%) but trails \emph{FG w/o Expl.} on both AP (53.20\% vs.\ 64.29\%) and DR (10.72\% vs.\ 12.11\%), because jointly generating long-form rationales divides model capacity and couples structured predictions with free-text generation at inference time.
When deployed as a first-stage representation regularizer (\emph{FG w/ Expl.} $\rightarrow$ \emph{FG w/o Expl.}, \textbf{DiagVul-FT}), however, explanation supervision encourages the model to learn the causal relationships between triggers and sinks before the second stage focuses exclusively on concise labels, lines, and CWEs.
Consequently, \textbf{DiagVul-FT} achieves the highest localization (28.69\% Line F1), CWE accuracy (20.80\% C@1), and overall DR (17.45\%)—outperforming \emph{Label only} $\rightarrow$ \emph{FG w/o Expl.} (13.33\% DR) by 4.12 percentage points despite sharing identical second-stage data and compute.
Under strict false-alarm budgets, concise target supervision retains a slight edge at the tightest 1\% ceiling (9.03\% vs.\ 8.95\% DR@1\% for \emph{FG w/o Expl.}), whereas at the 5\% budget \textbf{DiagVul-FT}'s superior causal precision dominates (13.70\% DR@5\%).

Although \textbf{DiagVul-FT} ranks fifth among the six fine-tuning strategies by AP (60.00\%), it correctly diagnoses more than three times as many vulnerabilities as the highest-ranked strategy, \emph{Label only}.
This discrepancy becomes particularly evident when we examine structured responses that correctly flag a vulnerable function.
Only 8.29\% of these responses from \emph{Label only} identify a reference root-cause line and rank the corresponding CWE first, compared with 24.91\% for \textbf{DiagVul-FT}.
Binary supervision thus rewards correct verdicts even when the underlying attribution is wrong, allowing strong detection scores to mask substantial diagnostic errors.

\begin{table}[!htbp]
  \caption{Evaluation on 359 vulnerable test functions from PrimeVul annotated via our framework.
  Match rates (\%) are three-run means.}
  \label{tab:rq2-primevul}
  \centering
  \vcperformancetablestyle
  \renewcommand{\arraystretch}{1.28}
  \newcommand{\matchdrop}[1]{\hspace{2pt}{\fontsize{7.5}{9.5}\selectfont
    \textcolor{DCMissing}{\(\downarrow\)\makebox[19pt][r]{#1}}}}
  \newcommand{\matchbest}[1]{\textbf{#1}}
  \definecolor{DetectionBar}{HTML}{B9D2DB}
  \definecolor{LocalizationBar}{HTML}{57969C}
  \definecolor{DiagBar}{HTML}{133E55}
  \newcommand{\matchkey}[2]{\textcolor{#1}{\rule{5pt}{5pt}}\,\textbf{#2}}
  \newcommand{\matchaxis}{%
    \begin{tikzpicture}[x=1.9pt,y=1pt,baseline=0pt]
      \path[use as bounding box] (0,-1) rectangle (65,6);
      \foreach \t in {0,20,40,60}
        \node[anchor=base,inner sep=0pt,text=DCMuted] at (\t,0) {\t};
    \end{tikzpicture}}
  \newcommand{\matchbars}[3]{%
    \begin{tikzpicture}[x=1.9pt,y=1pt,baseline=0pt]
      \renewcommand{\matchbest}[1]{##1}
      \fill[black!5] (0,-1) rectangle (65,6);
      \fill[DetectionBar] (0,-1) rectangle (#1,6);
      \fill[LocalizationBar] (0,-1) rectangle (#2,6);
      \fill[DiagBar] (0,-1) rectangle (#3,6);
      \foreach \t in {20,40,60} \draw[white,line width=0.45pt] (\t,-1) -- (\t,6);
    \end{tikzpicture}}
  \newcommand{\matchrow}[6]{#1 & \matchbars{#2}{#3}{#5} &
    \vcscore{#2} & \vcscore{#3}\matchdrop{#4} &
    \vcscore{#5}\matchdrop{#6} \\}
  \begin{tabular*}{\linewidth}{@{\extracolsep{\fill}}>{\vcperformancefont}lcccc@{}}
    \toprule
    \multicolumn{1}{@{}l}{\textbf{Model}} & \matchaxis &
    \matchkey{DetectionBar}{Label Match} & \matchkey{LocalizationBar}{Root-Cause Match} &
    \matchkey{DiagBar}{Diagnosis Rate} \\
    \midrule
    \matchrow{DeepSeek-Coder-V2-Lite}{\matchbest{61.19}}{12.63}{48.56}{0.56}{12.07}
    \matchrow{Devstral-Small-2-24B}{60.63}{17.36}{43.27}{2.60}{14.76}
    \matchrow{Llama-3.1-8B}{53.48}{11.14}{42.34}{0.19}{10.96}
    \matchrow{Qwen3.5-9B}{25.16}{8.17}{16.99}{1.58}{6.59}
    \matchrow{Qwen3-Coder-30B-A3B}{10.12}{5.20}{4.92}{1.58}{3.62}
    \matchrow{Qwen3.6-27B}{52.09}{\matchbest{23.31}}{28.78}{\matchbest{6.59}}{16.71}
    \bottomrule
  \end{tabular*}
\end{table}

To investigate whether this discrepancy also affects comparisons across models, we use the 359 vulnerable functions from the PrimeVul test set~\cite{ding2025primevul} for which our framework verified the root-cause lines and corresponding CWE.
We score the exact same responses from the six open-weight baselines with nonzero positive predictions under three progressively stricter definitions of a match: matching the \texttt{VUL} label alone (\emph{Label Match}), additionally pinpointing a reference root-cause line (\emph{Root-Cause Match}), and further ranking the corresponding CWE first (\emph{Diagnosis Rate}).
As Table~\ref{tab:rq2-primevul} shows, label-level evaluation severely overstates and distorts model capability.
Under \emph{Label Match}, DeepSeek-Coder-V2-Lite (61.19\%) and Devstral-Small-2-24B (60.63\%) appear to lead all models while Qwen3.6-27B places fourth (52.09\%).
Once a match requires locating the actual root cause, nearly four-fifths of DeepSeek-Coder-V2-Lite's credited detections vanish (a 48.56-point decrease to 12.63\%), along with over 70\% of Devstral-Small-2-24B's and Llama-3.1-8B's apparent hits—exposing that most true positives counted by binary metrics point to unrelated code.
Evaluating models by \emph{Diagnosis Rate} substantially changes their rankings: DeepSeek-Coder-V2-Lite falls to fifth place at 0.56\%, whereas Qwen3.6-27B—retaining far stronger causal localization (23.31\%)—rises to first place at 6.59\%.

\begin{rqanswer}
\textbf{Answer to RQ2:}
Binary detection scores can substantially overstate LLMs' diagnostic ability by rewarding correct vulnerability labels despite incorrect root-cause localization or weakness attribution.
Jointly evaluating root-cause localization and CWE classification distinguishes correct diagnoses from predictions that flag the right function for the wrong reason.
Selecting a fine-tuning strategy by AP alone would favor the least effective of the six strategies for diagnosis.
Fine-tuning on a corpus that pairs code with fine-grained annotations of root-cause lines and CWE types consistently improves diagnostic performance over label-only supervision, with the best results achieved through two-stage fine-tuning that further incorporates vulnerability explanations.
\end{rqanswer}

\FloatBarrier
\subsection{RQ3: Generalization Performance}
\label{sec:rq3-generalization}

To verify that the diagnostic gains of \textbf{DiagVul-FT} reflect transferable vulnerability reasoning rather than memorization of a few dominant weakness templates, we break down Qwen3.5-9B performance before and after fine-tuning across CWE categories on Test (Table~\ref{tab:rq3-cwe}(a)).
Base Qwen3.5-9B exhibits extreme category skew: aside from classic buffer copy flaws (CWE-120 at 48.00\% CWE Hits@3 and CWE-121 at 26.62\% Line F1), it scores 0\% CWE Hits@3 on common weaknesses such as NULL pointer dereference (CWE-476), unchecked return value (CWE-252), and incorrect buffer length access (CWE-805), while averaging just 4.44\% Line F1 and 2.06\% CWE Hits@3 across the 778 long-tail cases pooled in \emph{Other}.
Fine-tuning on \textbf{DiagVul} improves both localization and CWE attribution across every single major category and the long tail.
Gains are largest on weaknesses governed by explicit local arithmetic or bounds checks—such as integer overflow (CWE-190, rising from 7.32\% to 48.09\% Line F1 and 11.46\% to 70.83\% CWE Hits@3), incorrect length access (CWE-805, 7.86\% to 50.22\% Line F1), and buffer over-read (CWE-126, 0.54\% to 60.22\% CWE Hits@3)—where causal line and explanation supervision directly highlights triggering expressions.
Even on implicit post-call omissions such as CWE-252 (where the flaw lies in missing caller checks rather than a single faulty operator) and across the 778 diverse samples in \emph{Other}, \textbf{DiagVul-FT} more than quintuples long-tail Line F1 (4.44\% to 24.99\%) and increases CWE Hits@3 more than sevenfold (2.06\% to 15.04\%).
Furthermore, on nine held-out C/C++ functions from two weakness categories entirely absent from Train—non-reentrant function invocation (CWE-663) and multiple unlock (CWE-765)—fine-tuning improves Line F1 by 6.28 and 2.69 percentage points, respectively (Table~\ref{tab:rq3-cwe}(b)), indicating that learned unsafe-state localization transfers beyond seen taxonomy labels.

\begin{table}[htbp]
  \captionsetup{labelfont+=footnotesize,textfont+=footnotesize}
  \caption{Qwen3.5-9B performance by CWE before (Base) and after fine-tuning on DiagVul (\mbox{DiagVul-FT}). Scores are means over three runs (\%). $n$ is the sample count per run.}
  \label{tab:rq3-cwe}
  \centering
  \vcoriginalcwtablestyle
  \newcommand{\cwehead}[1]{{\fontsize{7.8}{9.4}\selectfont\bfseries #1}}
  \renewcommand{\arraystretch}{1.06}
  \scalebox{0.90}{%
  \begin{tabular}{@{}l@{\hspace{8pt}}c@{\hspace{8pt}}*{2}{>{\centering\arraybackslash}p{6.75em}}@{\hspace{12pt}}*{2}{>{\centering\arraybackslash}p{6.75em}}@{\hspace{\tabcolsep}}}
    \toprule
    & & \multicolumn{2}{c}{\cwehead{Line F1}} & \multicolumn{2}{c}{\cwehead{CWE Hits@3}} \\
    \cmidrule(lr){3-4}\cmidrule(lr){5-6}
    \cwehead{CWE} & \cwehead{$n$} & \cwehead{Base} & \cwehead{DiagVul-FT} & \cwehead{Base} & \cwehead{DiagVul-FT} \\
    \midrule
    \multicolumn{6}{@{}l}{\vcgrouplabel{(a) Test partition (top nine CWEs by frequency and the remaining CWEs pooled)}} \\
    \addlinespace[2pt]
    CWE-126 & 124 & \cellcolor[rgb]{0.9625,0.9762,0.9751}6.12 & \cellcolor[rgb]{0.7907,0.8675,0.8612}\textbf{34.10} & \cellcolor[rgb]{0.9967,0.9979,0.9978}0.54 & \cellcolor[rgb]{0.6304,0.7661,0.7549}\textbf{60.22} \\
    CWE-476 & 80 & \cellcolor[rgb]{0.9920,0.9949,0.9947}1.31 & \cellcolor[rgb]{0.8437,0.9011,0.8963}\textbf{25.47} & \textcolor[gray]{0.4}{0} & \cellcolor[rgb]{0.8184,0.8851,0.8796}\textbf{29.58} \\
    CWE-190 & 64 & \cellcolor[rgb]{0.9551,0.9716,0.9702}7.32 & \cellcolor[rgb]{0.7048,0.8132,0.8043}\textbf{48.09} & \cellcolor[rgb]{0.9297,0.9555,0.9534}11.46 & \cellcolor[rgb]{0.5652,0.7249,0.7117}\textbf{70.83} \\
    CWE-129 & 51 & \cellcolor[rgb]{0.9714,0.9819,0.9811}4.65 & \cellcolor[rgb]{0.7637,0.8505,0.8433}\textbf{38.49} & \cellcolor[rgb]{0.9880,0.9924,0.9920}1.96 & \cellcolor[rgb]{0.7071,0.8147,0.8058}\textbf{47.71} \\
    CWE-416 & 44 & \cellcolor[rgb]{0.9855,0.9908,0.9904}2.37 & \cellcolor[rgb]{0.8691,0.9172,0.9132}\textbf{21.32} & \cellcolor[rgb]{0.9581,0.9735,0.9722}6.82 & \cellcolor[rgb]{0.8140,0.8823,0.8767}\textbf{30.30} \\
    CWE-252 & 39 & \cellcolor[rgb]{0.9677,0.9796,0.9786}5.26 & \cellcolor[rgb]{0.9170,0.9475,0.9450}\textbf{13.52} & \textcolor[gray]{0.4}{0} & \cellcolor[rgb]{0.9423,0.9635,0.9617}\textbf{9.40} \\
    CWE-121 & 29 & \cellcolor[rgb]{0.8366,0.8966,0.8916}26.62 & \cellcolor[rgb]{0.7242,0.8255,0.8171}\textbf{44.93} & \cellcolor[rgb]{0.9647,0.9777,0.9766}5.75 & \cellcolor[rgb]{0.6613,0.7857,0.7754}\textbf{55.17} \\
    CWE-805 & 29 & \cellcolor[rgb]{0.9517,0.9695,0.9680}7.86 & \cellcolor[rgb]{0.6917,0.8049,0.7956}\textbf{50.22} & \textcolor[gray]{0.4}{0} & \cellcolor[rgb]{0.7672,0.8527,0.8456}\textbf{37.93} \\
    CWE-120 & 25 & \cellcolor[rgb]{0.8783,0.9230,0.9193}19.82 & \cellcolor[rgb]{0.6908,0.8043,0.7950}\textbf{50.38} & \cellcolor[rgb]{0.7054,0.8136,0.8046}48.00 & \cellcolor[rgb]{0.5908,0.7411,0.7287}\textbf{66.67} \\
    \midrule
    Other & 778 & \cellcolor[rgb]{0.9728,0.9828,0.9819}4.44 & \cellcolor[rgb]{0.8466,0.9029,0.8983}\textbf{24.99} & \cellcolor[rgb]{0.9874,0.9920,0.9916}2.06 & \cellcolor[rgb]{0.9077,0.9416,0.9388}\textbf{15.04} \\
    \midrule
    \multicolumn{6}{@{}l}{\vcgrouplabel{(b) Line F1 on additional cases with CWE labels absent from the training set}} \\
    \addlinespace[2pt]
    \multicolumn{6}{@{}c@{}}{\begin{tabular}{@{}*{3}{>{\centering\arraybackslash}p{44.4pt}}@{\hspace{22pt}}*{3}{>{\centering\arraybackslash}p{44.4pt}}@{}}
      \multicolumn{3}{@{}c@{\hspace{22pt}}}{\cwehead{CWE-663 \mdseries($n=4$)}} & \multicolumn{3}{@{}c@{}}{\cwehead{CWE-765 \mdseries($n=5$)}} \\
      \cmidrule(r{11pt}){1-3}\cmidrule(l{11pt}){4-6}
      \cwehead{Base} & \cwehead{DiagVul-FT} & \cwehead{$\Delta$ (pp)} & \cwehead{Base} & \cwehead{DiagVul-FT} & \cwehead{$\Delta$ (pp)} \\
      19.94 & \textbf{26.22} & \textcolor[rgb]{0.12,0.36,0.32}{\textbf{+6.28}} & 14.81 & \textbf{17.50} & \textcolor[rgb]{0.12,0.36,0.32}{\textbf{+2.69}} \\
    \end{tabular}} \\
    \bottomrule
  \end{tabular}}\par
\end{table}

\begin{table}[!htbp]
  \begingroup
  \caption{Qwen3.5-9B on Test and Test-Fresh. Scores are three-run means in percent except MCC. For each model and run, we select a threshold on each partition and use it for both TPR@5\% and DR@5\%.}
  \label{tab:rq3-transfer}
  \centering
  \vcperformancetablestyle
  \begin{tabular*}{\linewidth}{@{\extracolsep{\fill}}>{\vcperformancefont}l!{\hspace{1.4pt}}%
    *{4}{c}!{\hspace{2.5pt}}*{5}{c}@{}}
    \toprule
    \multicolumn{1}{@{}l}{\multirow{2}{*}[-2.7pt]{\vcperformancefont\textbf{Model}}} &
    \multicolumn{4}{c}{\textbf{Binary vulnerability detection}} &
    \multicolumn{5}{c@{}}{\textbf{Vulnerability diagnosis}} \\
    \cmidrule(lr){2-5}\cmidrule(l){6-10}
    & \textbf{MCC} & \textbf{AP} & \textbf{BAcc} & \textbf{TPR@5\%}
    & \textbf{L-F1}
    & \textbf{C@1} & \textbf{C@3} & \textbf{DR} & \textbf{DR@5\%} \\
    \midrule
    \multicolumn{10}{@{}l}{\vcgrouplabel{Test (original)}} \\
    Qwen3.5-9B (Base) & \vcscore{0.210} & \vcscore{20.64} & \vcscore{64.86} & \vcscore{16.89} & \vcscore{5.40} & \vcscore{1.98} & \vcscore{3.30} & \vcscore{1.56} & \vcscore{0.84} \\
    \textbf{DiagVul-FT} & \vcscore{\textbf{0.297}} & \vcscore{\textbf{60.00}} & \vcscore{\textbf{75.50}} & \vcscore{\textbf{57.38}} & \vcscore{\textbf{28.69}} & \vcscore{\textbf{20.80}} & \vcscore{\textbf{27.37}} & \vcscore{\textbf{17.45}} & \vcscore{\textbf{13.70}} \\
    \midrule
    \multicolumn{10}{@{}l}{\vcgrouplabel{Test-Fresh}} \\
    Qwen3.5-9B (Base) & \vcscore{\textbf{0.246}} & \vcscore{29.51} & \vcscore{\textbf{68.82}} & \vcscore{23.27} & \vcscore{9.77} & \vcscore{3.77} & \vcscore{6.29} & \vcscore{0.63} & \vcscore{0.63} \\
    \textbf{DiagVul-FT} & \vcscore{0.190} & \vcscore{\textbf{51.94}} & \vcscore{64.57} & \vcscore{\textbf{43.82}} & \vcscore{\textbf{28.15}} & \vcscore{\textbf{17.82}} & \vcscore{\textbf{30.82}} & \vcscore{\textbf{14.05}} & \vcscore{\textbf{9.22}} \\
    \bottomrule
  \end{tabular*}\par
\endgroup

\end{table}

Our evaluation on Test-Fresh, which covers the disclosure window from February to August 2026 (Section~\ref{sec:partitioning}), confirms that these capabilities extend to newly disclosed vulnerabilities (Table~\ref{tab:rq3-transfer}).
On Test-Fresh, \textbf{DiagVul-FT} matches its in-distribution localization level (28.15\% vs.\ 28.69\% Line F1, nearly tripling the base model's 9.77\%), lifts CWE Hits@3 nearly fivefold from 6.29\% to 30.82\%, and boosts DR more than twenty-two-fold from 0.63\% to 14.05\%.
In binary detection, second-stage training on a class-balanced subset shifts raw posterior probabilities upward relative to Test-Fresh's roughly 1:9 positive-to-negative ratio, lowering uncalibrated fixed-threshold MCC and BAcc at the default 0.5 cutoff.
Once evaluated independent of static threshold shift via ranking precision (AP rising from 29.51\% to 51.94\%) or evaluated under a practical 5\% false-positive rate cap, however, \textbf{DiagVul-FT}'s discriminative advantage transfers cleanly: TPR@5\% nearly doubles from 23.27\% to 43.82\%, while DR@5\% increases more than fourteenfold from 0.63\% to 9.22\%.

\begin{rqanswer}
\textbf{Answer to RQ3:}
Diagnostic improvements from fine-tuning on \textbf{DiagVul} generalize broadly beyond frequent bug templates—lifting localization and weakness attribution across both prevalent and long-tail CWEs, improving line localization on unseen weakness types, and transferring robustly to newly disclosed vulnerabilities in Test-Fresh under both unconstrained and false-positive-bounded evaluation.
\end{rqanswer}

\FloatBarrier
\subsection{RQ4: Ablation Study of the Annotation Framework}
\label{sec:rq4-components}

\begin{figure}[!t]
  \begin{minipage}{\linewidth}
    \captionsetup{type=figure}
  \centering
  \captionsetup[subfigure]{font=footnotesize,skip=2pt}
  \begin{subfigure}[t]{0.3955\linewidth}
    \centering
    \includegraphics[width=\linewidth]{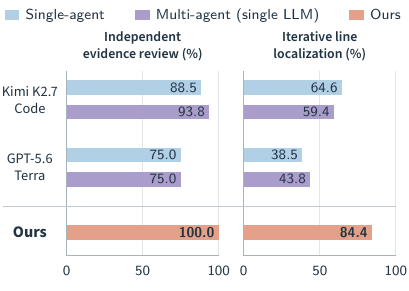}
    \caption{Agent collaboration}
    \label{fig:rq4-agent-collaboration}
  \end{subfigure}%
  \begin{subfigure}[t]{0.3441\linewidth}
    \centering
    \includegraphics[width=0.94\linewidth]{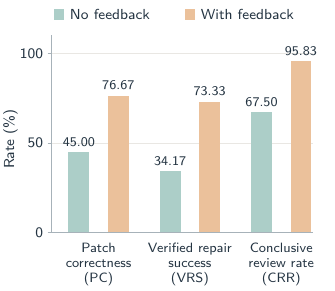}
    \caption{Review feedback}
    \label{fig:rq4-repair-endpoints}
  \end{subfigure}%
  \begin{subfigure}[t]{0.2604\linewidth}
    \centering
    \includegraphics[width=0.94\linewidth]{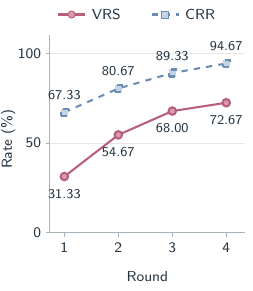}
    \caption{Cumulative performance}
    \label{fig:rq4-repair-rounds}
  \end{subfigure}
  \caption{Annotation outcomes under different agent configurations and review settings.
  In (a), each single-model team uses either Kimi or Terra for all six roles.
  Ours uses the model assignments in Section~\ref{sec:annotation-setup}.
  PC measures patch correctness, VRS requires correct repairs accepted and delivered
  by the workflow, and CRR measures the proportion of cases with conclusive reviews.}
  \label{fig:rq4-repair}
  \Description{Three panels show annotation outcomes on explicitly identified cohorts.
  Panel (a) reports success rates for independent evidence review and iterative line localization,
  in that order, on the same 96 vulnerable cases. Localization also requires an accepted repair.
  Single-agent Kimi achieves 88.5 and 64.6 percent, and the Kimi-only
  team achieves 93.8 and 59.4 percent. Single-agent GPT-5.6 Terra
  achieves 75.0 and 38.5 percent, and the Terra-only team achieves
  75.0 and 43.8 percent. Our framework achieves 100.0 and 84.4 percent.
  Panel (b), with 120 cases, shows patch correctness increasing from 45.00
  to 76.67 percent, verified repair success from 34.17 to 73.33 percent,
  and conclusive review rate from 67.50 to 95.83 percent.
  Panel (c), with 150 cases, contains exactly two curves: VRS is 31.33,
  54.67, 68.00, and 72.67 percent; CRR is 67.33, 80.67, 89.33, and
  94.67 percent across rounds one through four. The second round contributes
  the largest gain in both curves. Every rate axis starts at zero.}
  \end{minipage}
  \par
  \vspace{\floatsep}
  \begin{minipage}{\linewidth}
    \captionsetup{type=figure}
  \centering
  \captionsetup[subfigure]{font=footnotesize}
  \begin{subfigure}[t]{0.40\linewidth}
    \includegraphics[width=\linewidth]{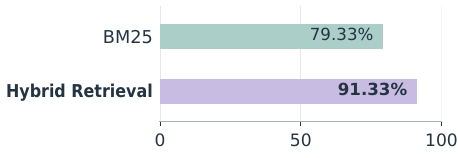}
    \caption{Top-20 retrieval accuracy}
    \label{fig:rq4-cwe-top20}
  \end{subfigure}\hspace{0.025\linewidth}
  \begin{subfigure}[t]{0.40\linewidth}
    \includegraphics[width=\linewidth]{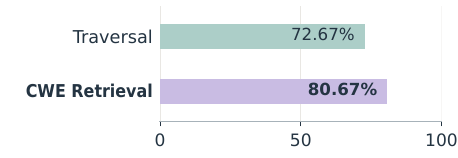}
    \caption{CWE classification accuracy}
    \label{fig:rq4-cwe-accuracy}
  \end{subfigure}

  \smallskip
  \begin{subfigure}[t]{0.40\linewidth}
    \includegraphics[width=\linewidth]{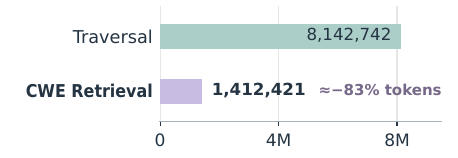}
    \caption{LLM token usage}
    \label{fig:rq4-cwe-tokens}
  \end{subfigure}\hspace{0.025\linewidth}
  \begin{subfigure}[t]{0.40\linewidth}
    \includegraphics[width=\linewidth]{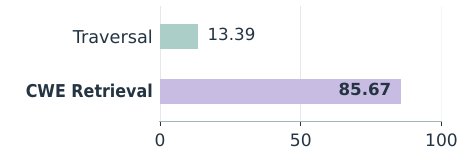}
    \caption{Correct predictions / 1M tokens}
    \label{fig:rq4-cwe-efficiency}
  \end{subfigure}
  \caption{Accuracy and efficiency of the CWE Retrieval module.
  Panel (a) evaluates hybrid retrieval against BM25; panels (b)--(d) compare
  the full module with CWE hierarchy traversal.}
  \label{fig:rq4-cwe}
  \Description{Four horizontal bar charts show the accuracy and efficiency of the CWE Retrieval module.
  Hybrid Retrieval improves top-20 retrieval accuracy from BM25's
  79.33 percent to 91.33 percent.
  Compared with Traversal, the CWE Retrieval module improves CWE classification accuracy
  from 72.67 to 80.67 percent,
  reduces total tokens from 8,142,742 to 1,412,421, increases correct
  predictions per million tokens from 13.39 to 85.67.
  All bars start at zero and carry their numerical values.
  A small label beside the module's token count shows the reduction
  rounded to approximately 83 percent relative to traversal.}
  \end{minipage}
\end{figure}

To disentangle the effects of multi-agent role decomposition and heterogeneous model assignment in the first two stages of vulnerable code annotation (Sections~\ref{sec:label-verification}--\ref{sec:iterative-localization}), we evaluate five configurations on an audited cohort of 96 randomly sampled vulnerable functions (Figure~\ref{fig:rq4-repair}\subref{fig:rq4-agent-collaboration}): single-agent baselines (self-reviewing up to four patch candidates per response) and homogeneous six-role teams using either Kimi K2.7 Code or GPT-5.6 Terra alone, alongside our heterogeneous framework.
The human reviewers from Section~\ref{sec:partitioning} judge \emph{independent evidence review} successful when the code supports the reported vulnerability mechanism. \emph{Iterative line localization} requires valid causal line annotations and an accepted, regression-free repair.
Our heterogeneous framework achieves 100.0\% success in evidence review and 84.4\% in line localization. The latter rate exceeds that of the strongest baseline (single-agent Kimi at 64.6\%) by 19.8 percentage points and those of the homogeneous Kimi-only (59.4\%) and Terra-only (43.8\%) teams by 25.0 and 40.6 percentage points, respectively.
Notably, expanding Kimi from a single agent to a homogeneous six-role team improves evidence review success (88.5\% to 93.8\%) by separating code and context inspection, yet lowers line localization success from 64.6\% to 59.4\%.
This divergence indicates that a generation-oriented coding backbone such as Kimi K2.7 Code is less suited to strict review adjudication: without an independent critic, deploying the same model across synthesis and review roles introduces correlated blind spots and multi-turn coordination drift, either prematurely accepting incomplete patches or issuing noisy revision critiques that destabilize an initially viable single-pass fix.
Conversely, GPT-5.6 Terra's stronger critical adjudication improves line localization in the multi-agent setting over single-agent self-review (38.5\% to 43.8\%), yet relying on Terra for all upstream discovery and synthesis roles leaves evidence review success at 75.0\%.
These contrasting failure modes demonstrate that role topology alone is insufficient; pairing high-recall open-weight coding models with a distinct frontier adjudicator is key to preventing error amplification across iterative handoffs.

We next examine the role of counterfactual repair feedback on 120 randomly sampled cases under an identical four-attempt cap, alongside cumulative convergence across review rounds on 150 randomly sampled cases (Figure~\ref{fig:rq4-repair}\subref{fig:rq4-repair-endpoints}--\subref{fig:rq4-repair-rounds}).
Compared with unguided resampling (\emph{No feedback}), structured invariant-violation feedback raises patch correctness (PC) from 45.00\% to 76.67\% and more than doubles verified repair success (VRS) from 34.17\% to 73.33\% (+39.17 percentage points), while elevating the conclusive review rate (CRR) from 67.50\% to 95.83\%.
Beyond guiding patch synthesis, explicit feedback narrows the gap between patch correctness and workflow-accepted delivery (73.33\% vs.\ 76.67\%, compared with 34.17\% vs.\ 45.00\% without feedback), ensuring that valid repairs are decisively confirmed to substantiate the underlying causal locations.
Across cumulative rounds, VRS climbs from 31.33\% in Round~1 to 54.67\%, 68.00\%, and 72.67\% by Round~4 (with CRR rising from 67.33\% to 94.67\%); Round~2 alone contributes over half of the total VRS gain (+23.34 points) by immediately resolving omitted boundary paths flagged in initial review, while Rounds~3--4 capture subtler multi-branch corner cases as returns diminish, supporting our choice of a four-round budget.

Finally, we ablate our CWE Retrieval module (Figure~\ref{fig:rq4-cwe}).
Augmenting BM25 with dense semantic retrieval, CWE graph expansion, and neural reranking raises top-20 retrieval accuracy from 79.33\% to 91.33\% (+12.00 percentage points, Figure~\ref{fig:rq4-cwe}\subref{fig:rq4-cwe-top20}), bridging the vocabulary gap between low-level C/C++ operations and abstract MITRE taxonomy definitions without enlarging the validation context.
On 150 challenging cases that had elicited initial reviewer disagreement—evaluated with the same Kimi K2.7 Code validator, causal evidence, and CWE~4.20 corpus with source CWE tags withheld—our retrieve-then-validate pipeline outperforms top-down LLM hierarchy traversal by 8.00 percentage points in classification accuracy (80.67\% vs.\ 72.67\%) while reducing LLM token consumption by 82.65\% (1.41M vs.\ 8.14M tokens), boosting efficiency more than sixfold from 13.39 to 85.67 correct assignments per million tokens (Figure~\ref{fig:rq4-cwe}\subref{fig:rq4-cwe-accuracy}--\subref{fig:rq4-cwe-efficiency}).
Top-down traversal incurs repeated multi-step prompting across taxonomy levels and suffers from irreversible early-branching errors when an ambiguous high-level Pillar is chosen, whereas flat comparison over hybrid-retrieved parent--child candidates avoids cascading tree errors at a fraction of the token cost.

\begin{rqanswer}
\textbf{Answer to RQ4:}
Each architectural component contributes decisively to annotation reliability and efficiency: heterogeneous collaboration prevents the self-confirmation and critique-drift bottlenecks of single-LLM multi-agent teams, structured review feedback more than doubles verified repair convergence within four rounds, and hybrid CWE retrieval with blinded validation surpasses top-down hierarchy traversal in accuracy at less than one-fifth the token cost.
\end{rqanswer}

\section{Discussion and Threats to Validity}
\label{sec:discussion}
\label{sec:threats}
\subsection{Discussion and Implications}
\label{sec:discussion-implications}

\noindent\textbf{Rethinking vulnerability benchmarking and post-training.}
For nearly a decade, machine-learning-based vulnerability detection has ranked models primarily on binary label agreement (accuracy, F1, MCC, or AP).
Our findings across \textbf{DiagVul} and PrimeVul (\hyperref[sec:rq2-matching]{RQ2}) expose a structural validity gap in label-only evaluation: models routinely achieve strong binary detection scores by exploiting surface statistical correlates—such as security-sensitive API names or pointer arithmetic density—while attributing alerts to infeasible paths or benign statements.
Reporting binary detection scores without verifying the underlying root-cause location and weakness mechanism therefore conflates statistical alerting with genuine vulnerability comprehension.
We advocate joint diagnostic matching under bounded false-alarm budgets (DR and DR@$r$) as a standard evaluation protocol, reflecting the practical reality that an alert is actionable only when it falls within realistic developer triage capacity and directs inspection to the true vulnerability mechanism.
For model development, our supervision ablations further show that scaling compute on binary labels (\emph{Label only} $\rightarrow$ \emph{Label only}) sharpens coarse decision boundaries without inducing causal localization, whereas single-stage explanation generation couples structured decisions with verbose text generation at inference time.
Decoupling causal representation grounding (\emph{FG w/ Expl.}) from concise diagnostic prediction (\emph{FG w/o Expl.}) provides a generalizable post-training curriculum: explicit causal and safeguard rationales regularize internal code representations during training while keeping downstream inference concise.

\smallskip
\noindent\textbf{Function-level static curation as a post-training substrate.}
Execution-based security benchmarks such as Cybench~\cite{zhang2025cybench} and SEC-bench~\cite{lee2025secbench} evaluate tool-using agents in containerized environments through capture-the-flag challenges, proof-of-concept reproduction, and test-verified patching.
While indispensable for end-to-end agent evaluation, dynamic repository benchmarks require reconstructing project-specific build environments, legacy dependencies, and reproducible exploit triggers for each instance~\cite{lee2025secbench}—an engineering bottleneck that constrains coverage across the breadth of projects and long-tail weakness categories required for large-scale LLM post-training.
Complementarily, even when repository-level auditing agents traverse multi-file codebases via search tools or static queries~\cite{li2025iris,guo2025repoaudit}, their final verdicts still hinge on atomic code-level causal reasoning: determining whether visible guards govern a sensitive operation along reachable paths and what weakness mechanism arises when protection fails~\cite{nguyen2025semantics}.
By coupling code-grounded causal analysis with build-agnostic counterfactual repair review, \textbf{DiagVul} scales verified diagnostic records to 140,140 functions across 439 CWE categories.
Isolating self-contained function-level mechanisms not only separates intrinsic causal code comprehension from repository-retrieval noise during evaluation, but also supplies the high-density foundational corpus needed for supervised fine-tuning and reasoning alignment before deploying backbone models inside repository-level agent scaffolds.

\smallskip
\noindent\textbf{Heterogeneous agent adjudication and deterministic static analysis.}
Multi-agent vulnerability auditors such as VulTrial deploy a single LLM backbone across mock-court debate roles to contest binary verdicts~\cite{widyasari2026vultrial}.
Our ablations (\hyperref[sec:rq4-components]{RQ4}) demonstrate that multi-agent topology alone does not ensure reliable reference construction: homogeneous single-LLM teams share inductive blind spots across generation and review, suffering from premature patch acceptance or noisy critique drift across rounds.
Reliable automated curation instead requires anchoring collaboration in explicit intermediate artifacts—safety invariants, localized candidate patches, and taxonomy-constrained CWE candidates—adjudicated by a distinct frontier critic.
This build-free LLM workflow also complements deterministic static analysis tools such as CodeQL and code property graph (CPG) analyzers~\cite{li2025iris,lekssays2025llmxcpg}.
Deterministic analyzers offer sound syntactic and data-flow queries when full compilation units and tailored CWE query suites are available, but struggle on standalone historical C/C++ functions lacking build configurations, external headers, or handcrafted rules across 439 weakness categories.
Integrating lightweight, build-free AST and program-dependence constraints as deterministic pre-filters ahead of heterogeneous agent adjudication represents a promising neuro-symbolic direction for future dataset curation and vulnerability diagnosis.

\subsection{Threats to Validity}
\label{sec:discussion-validity}

\noindent\textbf{Construct validity.}
Residual errors in automated annotations or subjective ambiguity in C/C++ code interpretation could affect reference quality.
We mitigate this threat by requiring code-supported causal paths, counterfactual repair verification, and blinded CWE validation during dataset construction, corroborated by an independent three-researcher blind audit of 4,510 samples that achieved 87.67\% full-record pre-adjudication agreement and over 90\% verified accuracy across all fields (Sections~\ref{sec:partitioning} and~\ref{sec:rq1-benchmark}).
Evaluating models with both component metrics (Line F1, CWE Hits@$k$) and strict single-response diagnostic matching (DR, DR@$r$) further ensures that partial hits are distinguished from complete diagnoses.

\smallskip
\noindent\textbf{Internal validity.}
Data leakage across splits or mismatched training budgets could confound experimental comparisons.
We prevent train--test leakage through multi-granularity Type-1/2/3 clone removal and lineage-graph connected-component partitioning that keeps pre- and post-patch pairs and cross-label near-clones within the same split, while screening Test-Fresh against all primary partitions.
In \hyperref[sec:rq2-matching]{RQ2}, equal-compute controls (\emph{Label only} $\rightarrow$ \emph{Label only}) and a shared class-balanced second-stage subset isolate the effect of supervision content; in \hyperref[sec:rq4-components]{RQ4}, matched cohorts, identical four-attempt caps, and withheld source CWE tags isolate role heterogeneity, review feedback, and hybrid retrieval.

\smallskip
\noindent\textbf{External validity.}
Our empirical conclusions focus on function-level C/C++ vulnerabilities whose root-cause or safeguard mechanisms are verifiable within the function scope.
To ensure broad representativeness within this domain, \textbf{DiagVul} unifies 12 public benchmarks with recent CVE-linked commits across 1,796 project labels and 439 CWE categories, and our evaluation spans ten open-weight and closed-source LLMs, two fine-tuned backbones, unseen CWE checks, and temporally separated 2026 disclosures in Test-Fresh (\hyperref[sec:rq3-generalization]{RQ3}).
Extending linked root-cause and weakness curation to memory-safe languages, inter-procedural vulnerability chains, and interactive repository-level agents remains an important avenue for future work.

\section{Related Work}
\label{sec:related-work}
Section~\ref{sec:introduction} compared existing vulnerability datasets with \textbf{DiagVul}; here we position our work relative to multi-agent code auditing, knowledge- and reasoning-enhanced vulnerability analysis, and executable security benchmarks.

Multi-agent frameworks for software engineering coordinate specialized roles through iterative critique and artifact exchange to improve code generation and review~\cite{qian2024chatdev,hong2024metagpt,tang2024codeagent}.
In vulnerability auditing, VulTrial~\cite{widyasari2026vultrial} structures detection as a mock-court debate among a security researcher, a code author, a moderator, and a review board; in smart-contract analysis, LLM-SmartAudit~\cite{wei2025llmsmartaudit} coordinates role-specialized agent conversations while Synapse~\cite{peng2026synapse} stages dedicated reasoning and code models with retrieved vulnerability templates.
Whereas these systems adjudicate binary or categorical audit verdicts at inference time, our framework orchestrates heterogeneous generation and frontier adjudication around verifiable intermediate contracts—safety invariants, counterfactual repairs, and anonymized CWE definitions—to construct high-precision diagnostic references at corpus scale.

A parallel line of research enriches vulnerability detection and localization with program context, domain specifications, or explicit reasoning supervision.
Context-aware methods ground statement-level localization and function-level detection in surrounding program dependencies~\cite{nguyen2024context}: Vul-RAG~\cite{du2026vulrag} retrieves historical cause-and-fix knowledge to guide target inspection, while IRIS~\cite{li2025iris}, RepoAudit~\cite{guo2025repoaudit}, and LLMxCPG~\cite{lekssays2025llmxcpg} couple LLM reasoning with CodeQL taint queries, on-demand repository data-flow traversal, or code property graph slicing.
To strengthen intrinsic model reasoning, COTVD~\cite{chen2026cotvd} guides function-level detection through structured chain-of-thought reasoning, R2Vul~\cite{weyssow2025r2vul} combines reasoning distillation with reinforcement learning from AI feedback, VulInstruct~\cite{zhu2026vulinstruct} mines historical security specifications to guide root-cause reasoning, and DagVul~\cite{lu2026dagvul} alongside CORRECT~\cite{li2025correct} evaluates whether model rationales match documented vulnerability mechanisms.
Complementing rationale-level scoring, \textbf{DiagVul} establishes code-verified bindings between root-cause lines and specific CWE mechanisms, enabling deterministic evaluation of whether a single prediction pinpoints both where and why a vulnerability arises.

Finally, execution-based security benchmarks such as Cybench~\cite{zhang2025cybench} and SEC-bench~\cite{lee2025secbench} evaluate autonomous agents in containerized environments through capture-the-flag subtasks, proof-of-concept reproduction, and test-verified patching.
While dynamic execution provides high-confidence outcome verification on reproducible tasks, \textbf{DiagVul} addresses the complementary need for corpus-scale, fine-grained causal supervision—providing 140,140 verified C/C++ records across 439 CWEs to train and benchmark the foundational diagnostic capabilities that both standalone models and downstream security agents require.

\section{Conclusion}
\label{sec:conclusion}
We showed that evaluating LLMs by function-level label agreement alone overestimates their ability to diagnose vulnerabilities.
To determine whether the location and weakness type predicted by a model match the same vulnerability, we constructed \textbf{DiagVul}, a large-scale C/C++ dataset.
Our multi-agent framework verifies the link between each vulnerability's root-cause lines and its specific CWE.
With binary supervision alone, Qwen3.5-9B identified both a root-cause line and the corresponding CWE in only 8.29\% of the responses that correctly flagged a vulnerable function.
Two-stage fine-tuning with \textbf{DiagVul}'s fine-grained annotations raised this proportion to 24.91\%.
These verified links provide a common basis for evaluating vulnerability diagnoses and training models through direct supervision or feedback on their predictions.

\bibliographystyle{ACM-Reference-Format}
\bibliography{references}

\end{document}